\documentclass[10pt,aps,prx,amsmath,amssymb,twocolumn,floatfix,superscriptaddress,showpacs,longbibliography]{revtex4-2}
\usepackage{bm,mathrsfs}
\usepackage{graphicx}
\usepackage{amsfonts,amssymb}
\usepackage{times}
\usepackage{url}
\usepackage{xcolor}
\usepackage[colorlinks,linkcolor=blue!50!cyan,citecolor=magenta,urlcolor=magenta]{hyperref}

\begin{document}

\title{Data-Free Generative Sampling from Functional Renormalization Group}

\author{Kanta Masuki}
\email{masuki@g.ecc.u-tokyo.ac.jp}
\affiliation{Department of Physics, The University of Tokyo, 7-3-1 Hongo, Bunkyo-ku, Tokyo 113-0033, Japan}

\author{Yuto Ashida}
\email{ashida@phys.s.u-tokyo.ac.jp}
\affiliation{Department of Physics, The University of Tokyo, 7-3-1 Hongo, Bunkyo-ku, Tokyo 113-0033, Japan}
\affiliation{Institute for Physics of Intelligence, The University of Tokyo, 7-3-1 Hongo, Bunkyo-ku, Tokyo 113-0033, Japan}

\date{\today}

\begin{abstract}
Generating equilibrium configurations directly from a microscopic action remains a central challenge for interacting many-body systems. We develop a framework that employs the functional renormalization group (FRG) to learn generative samplers from a microscopic action without equilibrium training data. At each RG scale, the Legendre correspondence between the Wilsonian interaction and the effective average action in FRG provides both a field configuration and its transport velocity from a chosen mean field. This supplies supervised training pairs without solving an inverse Legendre problem for each input. A learned velocity field generates microscopic configurations by transporting independent Gaussian inputs in the reverse RG direction. We validate the construction in zero dimensions and demonstrate sampling in one- and two-dimensional lattice $\phi^4$ theories using local potential approximations and simple convolutional neural networks, including lattices of size $64\times64$. The generated configurations reproduce local fluctuations and qualitative changes in collective behavior, while quantitative deviations remain near the two-dimensional transition. Using the same velocity teachers to pretrain a continuous normalizing flow reduces the number of reverse-KL updates needed to reach comparable proposal quality. On a $32\times32$ lattice, pretraining approximately doubles the effective sample size per proposal for the magnetization second moment after Metropolis--Hastings correction. These results establish a route from approximate effective actions to generative samplers and provide a physically informed initialization for exact sampling.
\end{abstract}

\maketitle

\section{Background and overview}
\label{sec:frgs:introduction}

Sampling field configurations $\phi$ from thermal equilibrium distributions determined by a microscopic action $S[\phi]$, or, equivalently, a Hamiltonian $H[\phi]$, is a fundamental task in physics \cite{newman1999monte}.
These configurations allow us to evaluate physical observables, such as correlation functions and thermodynamic quantities, and to investigate phase structure without explicitly calculating the partition function $Z$.
Since the direct evaluation of the partition function becomes prohibitively expensive as the number of degrees of freedom increases, sampling plays a fundamental role in modern many-body physics; its applications include statistical mechanics \cite{binder1997applications,newman1999monte}, molecular \cite{noe2020machine} and condensed-matter systems \cite{ceperley1995path,foulkes2001quantum}, and nonperturbative lattice field theory, including lattice quantum chromodynamics (QCD) \cite{kronfeld2012twenty}.

Markov chain Monte Carlo (MCMC) is the standard approach to such sampling problems \cite{metropolis1953equation,hastings1970monte}.
Starting from an initial configuration, one repeatedly applies stochastic updates designed to leave the target distribution invariant and, after an equilibration period, collects configurations to estimate equilibrium averages.
Since successive configurations along the Markov chain are correlated, the computational cost of obtaining effectively independent samples depends on how rapidly these correlations decay as the Markov chain evolves \cite{newman1999monte}.
In general, this cost can become problematic when transitions between physically relevant configurations are rare.
For example, near a critical point, the number of updates needed to obtain effectively independent configurations can grow substantially, a phenomenon known as critical slowing down \cite{hohenberg1977theory,wolff1990critical}.
Another well-known difficulty is topological freezing \cite{schaefer2011critical,luscher2011lattice}, in which transitions between topological sectors become strongly suppressed as the continuum limit is approached.
Collective updates, such as cluster algorithms \cite{swendsen1987nonuniversal,wolff1989collective}, can substantially improve sampling for suitable models, while the available improvements depend on the theory and its degrees of freedom.
These difficulties motivate complementary methods that generate configurations through global transformations rather than a long sequence of stochastic updates.

With rapid advances in computational science, generative models based on machine learning (ML) have attracted increasing attention as another approach to sampling problems \cite{rezende2015variational,dinh2017density,chen2018neural,noe2019boltzmann,wu2019solving,nicoli2020asymptotically,kohler2020equivariant,papamakarios2021normalizing}.
One of the main advantages of these ML-based methods is that, once trained, they can transform independent samples from a tractable reference distribution into independent microscopic configurations, avoiding a sequential Markov chain at the generation stage.
For example, normalizing flows can be trained directly from the microscopic action \cite{albergo2019flowbased,albergo2021introduction,deldebbio2021efficient,boyda2021sampling,gerdes2023learning} and have been applied to lattice gauge theories, including lattice QCD \cite{kanwar2020equivariant,albergo2022schwinger,abbott2023normalizing,abbott2024applications}.
See Refs.~\cite{cranmer2023advances,tomiya2025machine,kanwar2026machine} for reviews.
Still, training these models efficiently and stably while ensuring that they capture the main modes of the target distribution remains challenging, with mode collapse posing a particular difficulty for normalizing flows \cite{albergo2019flowbased,nicoli2023detecting,hackett2025flowbased}.

\begin{figure*}[t]
 \centering
 \includegraphics[width=\linewidth]{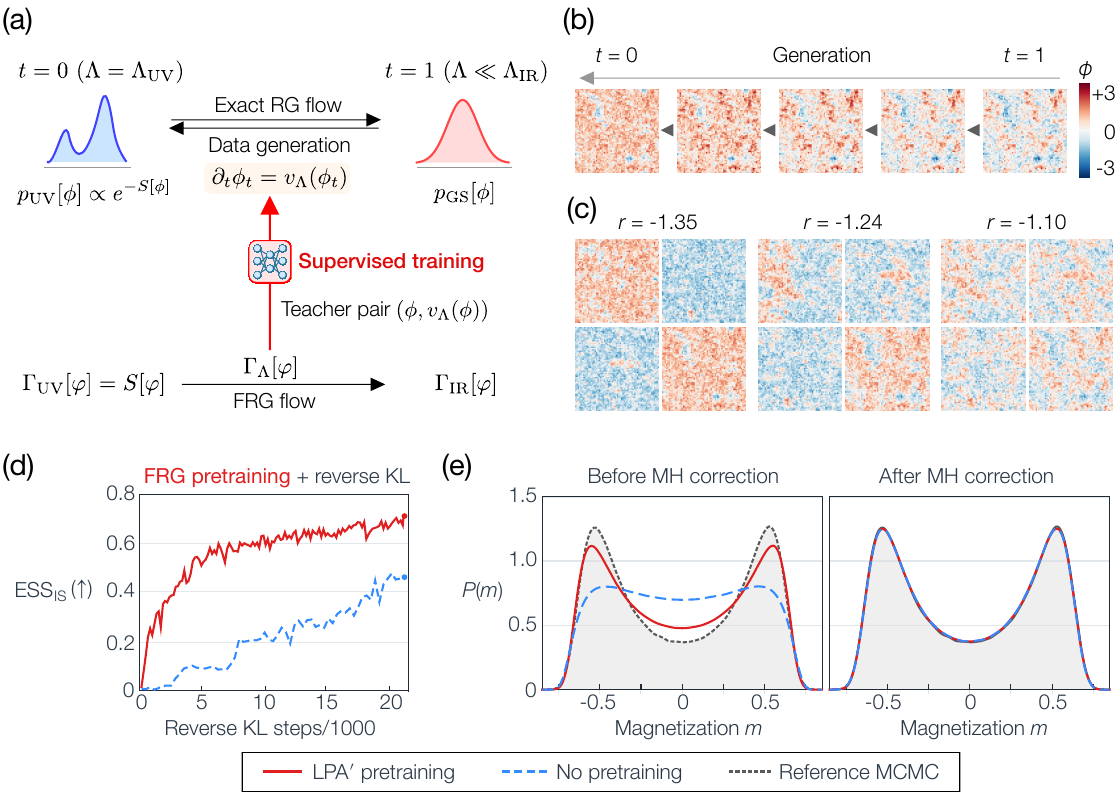}
 \caption{
\textbf{FRG-based generative sampling and pretraining of a continuous normalizing flow.}
(a) The exact RG flow connects the target at the ultraviolet endpoint ($t=0$) to the Gaussian reference at the infrared endpoint ($t=1$).
The FRG effective average action supplies input--velocity pairs for learning the reverse transport by supervised regression.
(b) A generation trajectory for two-dimensional lattice $\phi^4$ theory $S[\phi]=\sum_{x,y}(\phi_x-\phi_y)^2 +\sum_x(r\phi_x^2/2 + \phi_x^4/4)$ on a $64\times64$ lattice at $r=-1.35$, in the ordered phase.
(c) Representative configurations of the same lattice theory at $r=-1.35,-1.24,-1.10$ from left to right, illustrating the change from ordered to disordered configurations.
In panels (d) and (e), we train the continuous normalizing flows (CNFs) with (solid red line) and without (dashed blue line) FRG-based pretraining for the same theory on a periodic $32\times32$ lattice at $r=-1.24$.
(d) Comparison of the importance effective sample size (ESS) ratio estimated from $256$ configurations, which represents the quality of the CNF proposal distribution, during reverse-KL training.
(e) Comparison of the magnetization distributions $P(m)$ before (left) and after (right) independent Metropolis--Hastings (MH) corrections. We use the CNFs after $21{,}000$ reverse-KL updates.
The plots use the proposals and corresponding post-update states, respectively, from the next $1{,}048{,}576$ MH updates in each of the $16$ chains per CNF used in Table~\ref{tab:frgs:cnf-efficiency}.
}
\label{fig:frgs:overview}
\end{figure*}

More recently, generative models such as diffusion models \cite{sohldickstein2015deep,song2019generative,ho2020denoising,song2021scorebased} and flow matching \cite{lipman2023flow,liu2023flow,albergo2023stochastic} have achieved remarkable success in generating complex distributions.
Representative applications range from image and video generation \cite{rombach2022highresolution,ho2022video} to molecular structure generation \cite{hoogeboom2022equivariant,xu2022geodiff,xu2023geometric} and protein design \cite{watson2023de}.
These successes reveal the expression capability and generalization potential of generative models that create samples by progressively integrating learned ordinary or stochastic differential equations.
Moreover, approaches exploiting the multiscale structure of data, a feature also common in physical distributions, have been developed to improve generative performance \cite{guth2022wavelet,ho2022cascaded,hoogeboom2023blurring,rissanen2023generative,cotler2023renormalizing,skorokhodov2024hierarchical,sheshmani2025renormalization,jin2025pyramidal,masuki2026renormalization,masuki2025generative}, which naturally motivates efforts to apply the generative capabilities of diffusion models and flow matching to physical sampling \cite{huntsmith2024accelerating,wang2024diffusion,aarts2025combining}.

Still, applying diffusion models and flow matching directly to physical sampling is challenging because their standard training objectives rely on samples from the target distribution, which are precisely the configurations we seek to generate.
Recent studies have trained diffusion models for lattice field theory using either equilibrium configurations obtained from separate Monte Carlo simulations, such as Hamiltonian Monte Carlo (HMC) \cite{tan2026diffusion,alharazin2026diffusion}, or configurations generated by the model itself during training \cite{grinwald2026data,tomiya2026lattice}.

In this work, we seek to construct a generative sampler for generic interacting field theories by learning the transport velocity at intermediate scales from the microscopic action $S[\phi]$ itself, without using equilibrium configurations from the UV distribution $p_{\rm UV}(\phi)\propto e^{-S[\phi]}$.
To this end, we employ the framework of RG flow matching, in which the RG flow connects the microscopic distribution in the UV to a Gaussian reference in the IR \cite{masuki2026renormalization} (see Fig.~\ref{fig:frgs:overview}(a)).
Importantly, the transport velocity along this path can be evaluated \textit{directly} if the RG flow is solved exactly.
With this velocity field, we can, in principle, generate microscopic configurations by integrating the corresponding ordinary differential equation (ODE) from the IR to the UV, even without the need for training \cite{shenfeld2024exact,masuki2026renormalization}.
Based on a similar idea, approaches with physics-informed RG flows and physics-informed kernels (PIKs) use RG equations, including formulations in terms of effective actions, to construct field transformations for generative sampling \cite{ihssen2025physics,ihssen2025generative,ihssen2026solving}.
Still, computing the exact RG flow for a given microscopic action is difficult, and major demonstrations are limited to, e.g., zero-dimensional $\phi^4$ theory or Gaussian theories \cite{ihssen2025generative,ihssen2026solving}.
All in all, there is still a large gap between these RG-based generative modeling approaches and their practical application to high-dimensional interacting theories.

We address this problem by developing a framework that constructs explicit input--velocity teacher pairs from the effective average action of the functional RG (FRG) \cite{wetterich1993exact,dupuis2021the}, turning velocity learning at each RG scale into stable supervised regression (see Fig.~\ref{fig:frgs:overview}(a)).
In this framework, we obtain these pairs directly from a solution of the standard Wetterich equation.
Specifically, the Legendre correspondence between the effective average action $\Gamma_\Lambda[\varphi]$ and the Wilsonian interaction $V_\Lambda[\phi]$ allows us to choose a mean field $\varphi$ and directly calculate both a field configuration $\phi$ and the corresponding velocity $v_\Lambda(\phi)$ at each RG scale $\Lambda$.
Constructing these pairs directly from the mean field avoids the cost of solving an inverse Legendre problem for each training input.
This direct construction therefore efficiently supplies velocity teachers without requiring equilibrium configurations from the target distribution or equilibrium sampling at intermediate scales.
A regression model trained on these pairs provides the velocity field that transports independent Gaussian inputs to microscopic configurations in the reverse RG direction.

As a first demonstration of the FRG-based sampler, we generate field configurations from one- and two-dimensional lattice $\phi^4$ theories using the local potential approximation (LPA) and its extension, LPA$^\prime$, well-established approximations in FRG \cite{morris1994derivative,dupuis2021the}.
Figure~\ref{fig:frgs:overview}(b) and (c) show a generation trajectory and representative configurations on a $64\times64$ lattice, illustrating the emergence of ordered and disordered field configurations from Gaussian inputs.
We note that, since the FRG flow is solved approximately, the resulting sampler is also approximate, and its accuracy depends on the quality of the FRG approximation.
Using simple convolutional neural networks (CNNs), we find that the FRG sampler reproduces the qualitative behavior of physical observables in these theories well. On the other hand, quantitative discrepancies remain in collective fluctuations near the two-dimensional transition.

To demonstrate the broader applicability of the FRG-based framework, we construct an exact sampler using a continuous normalizing flow (CNF) pretrained on FRG velocity teachers.
Starting from the pretrained velocity field, we refine the CNF by reverse-KL training on the microscopic action and use the resulting distribution as the proposal for an independent Metropolis--Hastings (MH) sampler.
In two-dimensional $\phi^4$ theory on a $32\times32$ lattice near the transition, FRG pretraining substantially improves both the quality of the learned proposal and the statistical efficiency of the MH-corrected sampler.
Within a few thousand reverse-KL updates, the pretrained CNF reaches the importance effective sample size ratio attained by the CNF without pretraining after $21{,}000$ updates (Fig.~\ref{fig:frgs:overview}(d)).
Furthermore, at a fixed number of reverse-KL updates, the pretrained proposal better reproduces the equilibrium magnetization distribution (Fig.~\ref{fig:frgs:overview}(e), left).
As detailed below, the corresponding MH chain yields roughly twice the effective sample size per proposal for $m^2$.

Taken together, our framework establishes a route to constructing flow-based generative samplers directly from the microscopic action based on FRG calculations.
In particular, the solution to the Wetterich flow equation can efficiently supply velocity teachers that can be utilized for learning approximate samplers or pretraining exact samplers without equilibrium training data.

The remainder of this paper is organized as follows.
In Section~\ref{sec:frgs:framework}, we relate the RG transport velocity to the effective average action and derive the explicit teacher construction.
In Section~\ref{sec:frgs:implementation}, we describe functional approximations, supervised velocity learning, and the generation of field configurations.
In Section~\ref{sec:frgs:numerics}, we validate the construction in zero dimensions and test the resulting sampler in one- and two-dimensional lattice $\phi^4$ theories.
In Section~\ref{sec:frgs:cnf}, we use FRG velocity teachers to pretrain a continuous normalizing flow and evaluate both the learned proposal and the resulting Metropolis-corrected sampler.
Finally, in Section~\ref{sec:frgs:discussion}, we discuss the results and future directions.
Detailed derivations and numerical settings are described in the appendices, together with an auxiliary-field extension to a rotor model.

\section{From effective actions to transport velocities}
\label{sec:frgs:framework}

In this section, we first introduce the exact renormalization group (ERG) path along which UV configurations $\phi\sim p_{\rm UV}(\phi) \propto e^{-S[\phi]}$ can be generated from a Gaussian reference distribution.
We then relate its velocity field to the effective average action of the corresponding FRG.
The exact correspondence between these two RG representations provides a field map that allows us to construct input--velocity pairs without solving an inverse Legendre problem for each pair.
Detailed derivations are presented in Appendix~\ref{sec:frgs-app:appendix-theory}.

\subsection{Exact renormalization group transport}
\label{ssec:frgs:exact-transport}

To be concrete, we consider a real field $\phi\in\mathbb R^N$ on a finite lattice with $N=L^d$ sites and decompose its UV action as
\begin{align}
 S[\phi]&=\frac12(\phi, G_0^{-1}\phi)+V[\phi].\label{eq:frgs:action}
\end{align}
Here, $G_0>0$ is the reference Gaussian covariance, which we assume to be diagonal in the Fourier basis. 
A typical choice of $G_0$ is $G_0(k)=(k^2+m^2)^{-1}$, where $k$ is the Fourier wavenumber and $m$ is a reference mass. 
We note that the lattice spacing $a$ and system size $L$ set the UV and IR cutoff scales of the theory $S[\phi]$, $\Lambda_{\rm UV}=\pi/a$ and $\Lambda_{\rm IR}=\pi/L$, respectively. 
Throughout this work, we set the lattice spacing $a=1$.
The corresponding UV distribution is 
\begin{align}
    p_{\rm UV}(\phi) &= \frac{1}{Z}e^{-S[\phi]}.
\end{align} 
Here, $Z=\int\mathcal D\phi\,e^{-S[\phi]}$ is the partition function, where the measure $\mathcal D\phi$ on the finite lattice denotes $\mathcal D\phi=\prod_{i=1}^{N}d\phi_i$.
We note that the quadratic term $\frac{1}{2}(\phi,G_0^{-1}\phi)$ need not exactly coincide with the quadratic part of the microscopic action; their difference can be included in the interaction $V[\phi]$.

\begin{figure}
 \centering
 \includegraphics[width=\columnwidth]{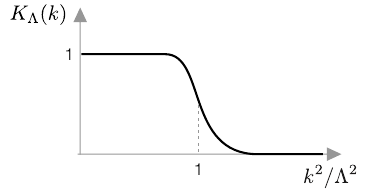}
 \caption{\textbf{Smooth momentum cutoff.} RG cutoff $K_t(k)=K_{\Lambda_t}(k)$ is close to one for $k\lesssim\Lambda_t$ and decreases toward zero for $k\gtrsim\Lambda_t$.
}
 \label{fig:frgs:cutoff}
\end{figure}

To construct the RG path, we first introduce a cutoff function $K_\Lambda(k)$ and write the Wilsonian effective theory as  
\begin{align}
    S_{\rm eff,\Lambda}[\phi] &= \frac{1}{2}(\phi, (K_\Lambda G_0)^{-1}\phi) + V_{\rm eff,\Lambda}[\phi].
\end{align}
The RG cutoff function $K_\Lambda(k)$ (see Fig.~\ref{fig:frgs:cutoff}) smoothly decreases from one to zero around $k\sim\Lambda$ as the wavenumber $k$ increases, suppressing high-wavenumber fluctuations while retaining modes $\phi_{k<\Lambda}$ below the RG scale.
To ensure that the effective theory preserves the correlation functions $\langle \phi_{k_1}\cdots\phi_{k_n}\rangle_{S_{\rm eff,\Lambda}}$ below the RG scale $\Lambda$, the effective interaction $V_{\rm eff,\Lambda}$ evolves along the Polchinski RG flow \cite{polchinski1984renormalization,rosten2012fundamentals} 
\begin{widetext}
\begin{align}
    \partial_\Lambda V_{\rm eff,\Lambda}[\phi]
    &= \frac12\left(\frac{\delta V_{\rm eff,\Lambda}}{\delta\phi},
        (\partial_\Lambda K_\Lambda)G_0
        \frac{\delta V_{\rm eff,\Lambda}}{\delta\phi}\right)-\frac12{\rm Tr}\left[
        (\partial_\Lambda K_\Lambda)G_0
        \frac{\delta^2 V_{\rm eff,\Lambda}}{\delta\phi^2}\right].\label{eq:frgs:polchinski}
\end{align}
\end{widetext}
The same effective interaction also admits the Gaussian-convolution representation:  
\begin{align}
    e^{-V_{\rm eff,\Lambda}[\phi]}
    &=\mathbb E_{\eta\sim\mathcal N(0,(I-K_\Lambda)G_0)}
        \left[e^{-V[\phi+\eta]}\right].
    \label{eq:frgs:convolution}
\end{align}

Along the exact RG flow described above, the Gaussian covariance $K_\Lambda G_0$ shrinks as the RG cutoff $\Lambda$ is lowered, and the distribution becomes singular as $p_{\rm eff,\Lambda}\propto e^{-S_{\rm eff,\Lambda}}\to \delta(|\phi|)$ in the IR limit $\Lambda\ll \Lambda_{\rm IR}$.
To eliminate this singular behavior and obtain a stable probability path suitable for generation, we rescale the field to keep the Gaussian covariance fixed \cite{masuki2025generative,masuki2026renormalization}.
To be concrete, we introduce the logarithmic RG time $t=-\tau\ln(\Lambda/\Lambda_{\rm UV})$ and write $K_t=K_{\Lambda_t}$.
We choose the RG timescale $\tau$ so that $\Lambda_{t=1}\ll\Lambda_{\rm IR}$. 
Using this time variable, we henceforth denote the rescaled field by $\phi$ and define the rescaled interaction, action, and probability density by
\begin{align}
 V_t[\phi]&:=V_{{\rm eff},\Lambda_t}\bigl[K_t^{1/2}\phi\bigr],
 \label{eq:frgs:rescaled-interaction}\\
 S_t[\phi]&:=S_{{\rm eff},\Lambda_t}\bigl[K_t^{1/2}\phi\bigr],\\
 p_t(\phi)&:=\frac1Z e^{-S_t[\phi]},
 \label{eq:frgs:path}
\end{align}
where $Z=\int\mathcal D\phi\,e^{-S_t[\phi]}$ normalizes the rescaled probability density.
Using Eq.~\eqref{eq:frgs:convolution}, we note that the rescaled interaction can be written explicitly as 
\begin{align}
    e^{-V_t[\phi]} &= \mathbb E_{\eta\sim\mathcal N(0,(I-K_t)G_0)} \bigl[e^{-V[K_t^{1/2}\phi+\eta]}\bigr].
\end{align}
As $t\to0$, the rescaling becomes the identity and $p_t$ approaches $p_{\rm UV}$.
On the other hand, as $t\to1$, $V_t[\phi]$ becomes independent of $\phi$, so $p_t$ approaches the fixed Gaussian reference $p_{\rm GS}=\mathcal N(0,G_0)$.
This rescaled path therefore connects the microscopic distribution $p_{\rm UV}$ to a Gaussian reference $p_{\rm GS}$, as in Refs.~\cite{masuki2026renormalization,masuki2025generative}.

Importantly, the transport along this rescaled probability path can be generated by the ODE with the RG velocity field $v_t(\phi)$ as 
\begin{align}
 \frac{d\phi_t}{dt} &= v_t(\phi_t),\\
 v_t(\phi) &=-\frac{1}{2} \frac{G_0\partial_t K_t}{K_t} \frac{\delta V_t[\phi]}{\delta\phi}.
 \label{eq:frgs:exact-velocity}
\end{align}
Indeed, one can check that the rescaled probability density $p_t$ and the RG velocity field $v_t$ satisfy the continuity equation \cite{polchinski1984renormalization,masuki2026renormalization},
\begin{align}
    \partial_t p_t+ \frac{\delta}{\delta\phi}\cdot(p_tv_t)&=0.
\end{align}
Here, $(\delta/\delta\phi)\cdot(p_tv_t)$ denotes the sum $\sum_i \frac{\delta}{\delta\phi_i}[p_t(\phi)v_{t,i}(\phi)]$, where $i$ labels the lattice sites.
Thus, starting from Gaussian configurations $\phi_1\sim p_{\rm GS}$, one can generate microscopic UV configurations $\phi_0\sim p_{\rm UV}$ by integrating $d\phi_t/dt=v_t(\phi_t)$ backward from $t=1$ to $t=0$.

To use this velocity field for generation, we need to evaluate the interaction gradient $\delta V_t[\phi]/\delta\phi$ at intermediate RG scales as in Eq.~\eqref{eq:frgs:exact-velocity}.
In principle, this gradient can be obtained by solving the exact RG flow~\eqref{eq:frgs:polchinski} or exactly evaluating the Gaussian convolution~\eqref{eq:frgs:convolution}.
However, the former requires solving a functional flow with general interactions, while the latter involves a high-dimensional integral, making direct evaluation impractical for high-dimensional interacting systems.
Below, we therefore relate the RG velocity field to the effective average action in the FRG, whose flow can be treated using a variety of established approximation schemes \cite{wetterich1993exact,morris1994derivative,dupuis2021the}.

\subsection{Effective actions and the Legendre correspondence}
\label{ssec:frgs:legendre}

We first define the effective average action for the RG path introduced above.
To this end, we introduce a regulated theory whose Gaussian part has covariance $(I-K_t)G_0$ \cite{wetterich1993exact,dupuis2021the}:
\begin{align}
 \widetilde S_t[\phi]&=S[\phi]+\frac12(\phi,R_t\phi),\\
 R_t&=\frac{K_t}{(1-K_t)G_0}.
 \label{eq:frgs:regulator}
\end{align}
Here the regulator is chosen as $R_t=[(I-K_t)G_0]^{-1}-G_0^{-1}$.
The connected generating functional of this regulated theory is
\begin{align}
 \widetilde W_t[J]&=\ln\int\mathcal D\phi\,
 e^{-\widetilde S_t[\phi]+(J,\phi)}.
 \label{eq:frgs:generating-functional}
\end{align}
We note that its second derivative gives the field covariance matrix,
\begin{align}
 \frac{\delta^2\widetilde W_t[J]}{\delta J_i\delta J_j}
 &=\langle\phi_i\phi_j\rangle_{\widetilde S_t,J}
 -\langle\phi_i\rangle_{\widetilde S_t,J}
  \langle\phi_j\rangle_{\widetilde S_t,J}.
 \label{eq:frgs:connected-covariance}
\end{align}
This covariance matrix is positive definite, so $\widetilde W_t[J]$ is convex.
Here $\langle\cdot\rangle_{\widetilde S_t,J}$ denotes the normalized average with weight $e^{-\widetilde S_t[\phi]+(J,\phi)}$.

Following the FRG formulation, we define the effective average action by the modified Legendre transform
\begin{align}
 \Gamma_t[\varphi]
 &=\sup_J\{(J,\varphi)-\widetilde W_t[J]\}
 -\frac12(\varphi,R_t\varphi).
 \label{eq:frgs:eaa}
\end{align}
Since $\widetilde W_t[J]$ is convex, the maximizing source in Eq.~\eqref{eq:frgs:eaa} is determined by 
\begin{align}
 \varphi&=\frac{\delta\widetilde W_t[J]}{\delta J}
 =\langle\phi\rangle_{\widetilde S_t,J}.
 \label{eq:frgs:mean-field}
\end{align}
This relation identifies $\varphi$ as the mean field of the regulated theory, distinct from the fluctuating field $\phi$.
The effective average action satisfies the Wetterich equation \cite{wetterich1993exact},
\begin{align}
 \partial_t\Gamma_t[\varphi]
 &=\frac12\operatorname{Tr}\left[
 \frac{\partial_t R_t}{\Gamma_t^{(2)}[\varphi]+R_t}\right],
 \label{eq:frgs:wetterich}
\end{align}
where $\Gamma_t^{(2)}[\varphi]$ is the matrix with entries $\delta^2\Gamma_t[\varphi]/(\delta\varphi_i\delta\varphi_j)$, and the trace is taken over the lattice sites. See Appendix~\ref{ssec:frgs-app:polchinski-wetterich-relation} for a derivation.

The Legendre correspondence~\eqref{eq:frgs:eaa} allows us to obtain the interaction gradient needed for transport from derivatives of the effective average action.
We denote the interaction part of $\Gamma_t[\varphi]$ by $\Gamma_t^I[\varphi]=\Gamma_t[\varphi]-\frac12(\varphi,G_0^{-1}\varphi)$.
With the regulator above, the rescaled interaction obeys the modified Legendre relation \cite{morris1994the,morris2005equivalence}
\begin{widetext}
\begin{align}
 V_t[\phi]&=\min_{\varphi}\left\{
 \Gamma_t^I[\varphi]+\frac12\left(\varphi-K_t^{1/2}\phi,
 [(I-K_t)G_0]^{-1}(\varphi-K_t^{1/2}\phi)\right)\right\}+c_t,
 \label{eq:frgs:legendre}
\end{align}
\end{widetext}
where $c_t$ is independent of the field and does not affect the velocity (see Appendix~\ref{sec:frgs-app:appendix-theory} for the derivation). 
The stationary condition with respect to $\varphi$ and differentiation with respect to $\phi$ give
\begin{align}
    K_t^{1/2}\phi&=\varphi+(I-K_t)G_0\frac{\delta\Gamma_t^I[\varphi]}{\delta\varphi},
    \label{eq:frgs:field-map}\\
    \frac{\delta V_t[\phi]}{\delta\phi}
    &=K_t^{1/2}\frac{\delta\Gamma_t^I[\varphi]}{\delta\varphi}.
    \label{eq:frgs:gradient-map}
\end{align}

Importantly, the relations~\eqref{eq:frgs:field-map} and \eqref{eq:frgs:gradient-map} allow us to determine both the field input $\phi$ and the interaction gradient required for its velocity $v_t(\phi)$ in Eq.~\eqref{eq:frgs:exact-velocity} by choosing a mean field $\varphi$.
Thus, once the effective average action $\Gamma_t[\varphi]$ is available, the pair $(\phi, v_t(\phi))$ can be calculated directly from its field derivatives, without following the ERG flow~\eqref{eq:frgs:polchinski} or evaluating the high-dimensional Gaussian convolution~\eqref{eq:frgs:convolution}.
In the next subsection, we use this map to construct explicit input--velocity teacher pairs for supervised learning.

\subsection{Construction of velocity teachers}
\label{ssec:frgs:teachers}

Substituting the field and gradient maps in Eqs.~\eqref{eq:frgs:field-map} and~\eqref{eq:frgs:gradient-map} into the RG velocity in Eq.~\eqref{eq:frgs:exact-velocity} gives an explicit construction of input--velocity teacher pairs.
Choosing a mean field $\varphi$ determines the field input $\phi$ and the corresponding velocity field $v_t(\phi)$ through
\begin{align}
    \phi &=K_t^{-1/2}\left[\varphi+ (1-K_t)G_0 \frac{\delta \Gamma_t^I[\varphi]}{\delta\varphi}\right],\label{eq:frgs:teacher-input}\\
    v_t(\phi) &=-\frac12\partial_t K_tG_0K_t^{-1/2} \frac{\delta \Gamma_t^I[\varphi]}{\delta\varphi}.\label{eq:frgs:teacher-velocity}
\end{align}
Both components are obtained directly from the same mean field $\varphi$, without solving an inverse Legendre problem for each pair.
Once the functional gradient is available, constructing these pairs requires only known linear operations, which are diagonal in wavenumber space for a translation-invariant lattice theory. 

Equation~\eqref{eq:frgs:teacher-velocity} relates the effective average action $\Gamma_t[\varphi]$ to the velocity field $v_t(\phi)$, which generates transport from the Gaussian reference $p_{\rm GS}$ to the UV distribution $p_{\rm UV}$ in the reverse RG direction.
Still, these expressions do not directly provide the velocity $v_t(\phi)$ at an arbitrary field input $\phi$; evaluation at a prescribed input $\phi$ would require solving the field map~\eqref{eq:frgs:field-map} for the corresponding mean field $\varphi$.
Therefore, to learn the map $\phi\mapsto v_t(\phi)$, we train a neural network by regression on pairs $(\phi, v_t(\phi))$ obtained from Eqs.~\eqref{eq:frgs:teacher-input} and~\eqref{eq:frgs:teacher-velocity}.
During training, we vary the mean field $\varphi$ so that the resulting field inputs $\phi$ cover a sufficiently broad domain.
The trained model then evaluates the velocity directly from $\phi$, avoiding an inverse solve at each ODE step during generation.
In the following section, we describe the selection of teacher inputs, supervised learning, and configuration generation.

\section{Sampling with approximate functional flows}
\label{sec:frgs:implementation}

If the FRG flow can be solved exactly, the construction in the preceding section provides exact velocity fields as teachers for supervised learning.
In practice, for interacting field theories, the Wetterich equation~\eqref{eq:frgs:wetterich} generally needs to be solved approximately within a suitable functional ansatz for the effective average action.
An important advantage of our framework is that a variety of established approximation schemes in the FRG can be used to compute the effective average action and systematically improve its description of interactions \cite{berges2002nonperturbative,dupuis2021the}.
By using these approximations to construct velocity teachers, one can expect supervised learning to yield generative samplers that capture the physics of the system.

To be concrete, we apply our formalism to lattice $\phi^4$ theories in up to two dimensions.
In zero dimensions, the FRG flow is an equation for a function of a single field variable and can be solved to numerical precision without truncating its field dependence.
For the one- and two-dimensional theories, we instead use LPA and LPA$^\prime$ \cite{morris1994derivative,dupuis2021the} to approximate the effective average action.
Below, we describe these approximations and their flow equations, then explain how the resulting effective average actions supply teacher pairs for velocity learning and configuration generation.
Detailed derivations and numerical solution methods are presented in Appendix~\ref{sec:frgs-app:appendix-numerics}.
The numerical results are presented in Section~\ref{sec:frgs:numerics}.

\subsection{\texorpdfstring{Local potential approximations for lattice $\phi^4$ theory}{Local potential approximations for lattice phi4 theory}}
\label{ssec:frgs:functional-approximation}

We consider a periodic hypercubic lattice of $N=L^d$ sites, with lattice spacing set to one, and define the scalar $\phi^4$ action by
\begin{align}
 S[\phi]&=\frac\kappa2\sum_{\langle xy\rangle}(\phi_x-\phi_y)^2
       +\sum_x U_{\rm UV}(\phi_x).
 \label{eq:frgs:lattice-action}
\end{align}
Each nearest-neighbor bond is counted once.
For the numerical $\phi^4$ benchmarks, we choose the microscopic local potential $U_{\rm UV}(\phi)=r\phi^2/2+g\phi^4/4$ and set $g=1$ and $\kappa=1$.
We vary $r$ to change the bare potential from a single well for $r>0$ to a double well for $r<0$.
The effective action $\Gamma_t[\varphi]$ evolves according to the Wetterich equation~\eqref{eq:frgs:wetterich}, starting from the microscopic action $\Gamma_{\rm UV}[\varphi]=S[\varphi]$.

LPA and LPA$^\prime$ retain the field dependence of the local potential while approximating the spatial dependence of the effective action by a quadratic gradient term \cite{morris1994derivative,machado2010from,dupuis2021the}.
More specifically, we use the following ansatz for the effective action:
\begin{align}
    \widehat\Gamma_t[\varphi]
    &=\frac{Z_t}{2}(\varphi, D_\kappa\varphi) + \sum_i U_t(\varphi_i).\label{eq:frgs:lpa}
\end{align}
Here $t=-\tau\ln(\Lambda/\Lambda_{\rm UV})$ is the logarithmic RG time, and the local potential $U_t(\varphi)$ is a scale-dependent function of a single real field variable.
The lattice kinetic operator $D_\kappa$ is defined by
\begin{align}
 (D_\kappa\varphi)_x
 &=\kappa\sum_{\mu=1}^d(2\varphi_x-\varphi_{x+\hat e_\mu}-\varphi_{x-\hat e_\mu}),
 \label{eq:frgs:kinetic-operator}
\end{align}
where $\hat e_\mu$ ($\mu=1,\ldots, d$) is the unit vector in the $\mu$-th direction. 
We note that $D_\kappa$ is diagonal in the Fourier basis, with eigenvalues given by
\begin{align}
 \varepsilon(\bm k)&=2\kappa\sum_{\mu=1}^d(1-\cos k_\mu).
 \label{eq:frgs:lattice-dispersion}
\end{align}
We note that LPA fixes $Z_t=1$, whereas LPA$^\prime$ retains a field-independent running $Z_t$ with initial condition $Z_{t=0}=1$.

Below, we use the regulator \cite{berges2002nonperturbative,dupuis2021the}
\begin{align}
 R_t(\bm k)&=\frac{Z_tA(\bm k)}{\exp[A(\bm k)/\Lambda_t^2]-1},
 \label{eq:frgs:lpa-regulator}
\end{align}
where $A(\bm k)=\varepsilon(\bm k)+m^2$, with the reference mass $m>0$, and $\Lambda_t=\Lambda_{\rm UV}e^{-t/\tau}$.
Using this regulator, we evaluate the Wetterich equation on a uniform mean field $\varphi_x=\rho$ to obtain the flow of the local potential,
\begin{align}
 \partial_t U_t(\rho)
 &=\frac1{2N}\sum_{\bm k}
 \frac{\partial_t R_t(\bm k)}{Z_t\varepsilon(\bm k)+U_t''(\rho)+R_t(\bm k)}.
 \label{eq:frgs:lpa-flow}
\end{align}
The momentum sum runs over $k_\mu=2\pi n_\mu/L$, with integer $n_\mu$ satisfying $-L/2\leq n_\mu<L/2$ for each direction $\mu=1,\ldots,d$, and includes the zero mode.
In the limit $L\to\infty$, the normalized sum becomes an integral over the first Brillouin zone $\mathcal B=[-\pi,\pi)^d$:
\begin{align}
 \frac1N\sum_{\bm k}f(\bm k)
 &\longrightarrow\int_{\mathcal B}\frac{d^dk}{(2\pi)^d}\,f(\bm k).
 \label{eq:frgs:momentum-sum-limit}
\end{align}

\begin{figure*}[t]
    \centering
    \includegraphics[width=.85\textwidth]{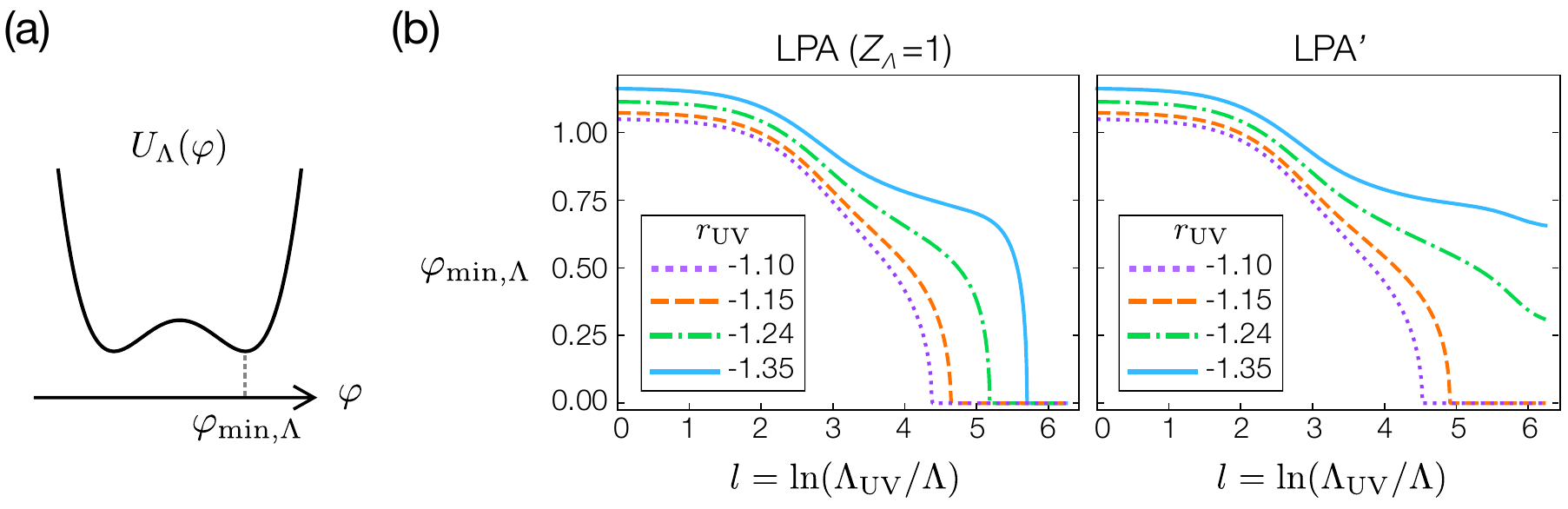}
    \caption{\textbf{FRG flow of the potential minimum of 2D $\phi^4$ model.}
    (a) Nonnegative minimum position $\varphi_{\min,\Lambda}$ of the effective potential $U_\Lambda(\varphi)$.
    (b) Flows on the infinite square lattice in LPA (left) and LPA$^{\prime}$ (right), shown in unrescaled field units.
    LPA$^{\prime}$ retains nonzero minima for deeper bare wells, whereas LPA returns to the origin for all parameters shown.
    The calculations use $g=\kappa=1$ in Eq.~\eqref{eq:frgs:lattice-action} and the regulator~\eqref{eq:frgs:lpa-regulator} with $m^2=1/16$. The thermodynamic limit \(L\to\infty\) is taken by replacing the summation over \(k\) in the FRG flow equations \eqref{eq:frgs:lpa-flow} and \eqref{eq:frgs:lpa-prime-z-flow} by the integral in Eq.~\eqref{eq:frgs:momentum-sum-limit}.}
    \label{fig:frgs:infinite-lattice-minimum-flows}
\end{figure*}

To close the flow in LPA$^\prime$, we also determine the evolution of $Z_t$ from the momentum dependence of the two-point vertex at the nonnegative running minimum $\rho_{0,t}$.
For the $d$-dimensional hypercubic lattice with $\kappa=1$, we average the projections at the smallest nonzero momenta $p_{\min}\hat e_\mu$ over the $d$ lattice directions.
With $p_{\min}=2\pi/L$ and $\varepsilon_{\min}=4\sin^2(\pi/L)$, this gives the flow for $Z_t$ as 
\begin{align}
 \partial_t Z_t&=\frac{[U_t'''(\rho_{0,t})]^2}{N\varepsilon_{\min}}
 \sum_q\partial_t R_t(q)\mathcal G_t(q;\rho_{0,t})^2\nonumber\\
 &\quad\times\left[\frac1d\sum_{\mu=1}^d
              \mathcal G_t(q+p_{\min}\hat e_\mu;\rho_{0,t})
              -\mathcal G_t(q;\rho_{0,t})\right].
 \label{eq:frgs:lpa-prime-z-flow}
\end{align}
Here $\mathcal G_t(q;\rho)=[Z_t\varepsilon(q)+R_t(q)+U_t''(\rho)]^{-1}$, and shifted momenta are taken modulo the reciprocal lattice vectors (see Appendix~\ref{ssec:frgs-app:lattice-phi4} for the derivation).
Solving these flow equations from the microscopic initial conditions yields $U_t$ and $Z_t$ at intermediate RG scales.

The flow of the potential minimum provides a direct picture of how field fluctuations modify the bare double-well potential.
Figure~\ref{fig:frgs:infinite-lattice-minimum-flows} compares the flow of $\varphi_{\min,t}=\operatorname*{arg\,min}_{\varphi\geq0}U_t(\varphi)$ of two-dimensional \(\phi^4\) theory in LPA and LPA$^\prime$ for the same bare quadratic coefficients.
In LPA, the minimum returns to the origin for all four parameters shown.
In LPA$^\prime$, the minimum returns to the origin for shallower bare wells but remains nonzero in the IR for deeper wells with more negative $r$.
These nonzero minima are consistent with an ordered regime of two-dimensional $\phi^4$ theory, in which the limiting effective potential $U_{\Lambda\to 0}(\varphi)$ develops a finite flat interval around $\varphi=0$ \cite{dupuis2021the}.
Allowing $Z_t$ to run thus captures the phase transition of two-dimensional $\phi^4$ theory missed by LPA for the parameters shown.
Motivated by this observation, we use LPA$^\prime$ for $d=2$ and LPA for $d=1$ in the FRG-based sampling below.

\subsection{Teacher generation and supervised velocity learning}
\label{ssec:frgs:regression}

For sampling on the finite lattice, we construct teacher pairs using Eqs.~\eqref{eq:frgs:teacher-input} and~\eqref{eq:frgs:teacher-velocity}.
In these expressions, we replace the exact effective action $\Gamma_t[\varphi]$ by the approximation $\widehat\Gamma_t[\varphi]$ obtained in LPA or LPA$^\prime$.
We define the corresponding interaction part by $\widehat\Gamma_t^I=\widehat\Gamma_t-\frac12\varphi^{\mathsf T}G_0^{-1}\varphi$, with $G_0=(D_\kappa+m^2)^{-1}$.
The functional derivative needed for teacher generation is then
\begin{align}
 \left[\frac{\delta\widehat\Gamma_t^I[\varphi]}{\delta\varphi}\right]_x
 &=(Z_t-1)(D_\kappa\varphi)_x
       +U_t'(\varphi_x)-m^2\varphi_x.
 \label{eq:frgs:lpa-gradient}
\end{align}
Substituting this derivative into Eqs.~\eqref{eq:frgs:teacher-input} and~\eqref{eq:frgs:teacher-velocity}, we obtain the following expressions for the field input $\mathcal T_t(\varphi)$ and its corresponding velocity field $\widehat v_t(\mathcal T_t(\varphi))$:
\begin{widetext}
\begin{align}
 \phi=\mathcal T_t(\varphi)
 &:=K_t^{-1/2}\left\{\varphi+(1-K_t)G_0
 \left[(Z_t-1)D_\kappa\varphi+U_t'(\varphi)-m^2\varphi\right]\right\},
 \label{eq:frgs:lpa-teacher-input}\\
 \widehat v_t\bigl(\mathcal T_t(\varphi)\bigr)
 &=-\frac12\partial_t K_tG_0K_t^{-1/2}
 \left[(Z_t-1)D_\kappa\varphi+U_t'(\varphi)-m^2\varphi\right].
 \label{eq:frgs:lpa-teacher-velocity}
\end{align}
\end{widetext}
We note that the teacher evaluation for a given mean field $\varphi$ requires only pointwise evaluations of $U_t'(\varphi_x)$ and known linear operations.

To learn the velocity field, we draw an RG time $t$ uniformly from $[0,1]$ and a mean field $\varphi$ from a proposal distribution $\nu_t(\varphi)$ of our choice.
We train a neural network $v_\theta(\phi,t)$ on the teacher pairs $(\mathcal T_t(\varphi),\widehat v_t(\mathcal T_t(\varphi)))$ given by Eqs.~\eqref{eq:frgs:lpa-teacher-input} and~\eqref{eq:frgs:lpa-teacher-velocity} by minimizing
\begin{widetext}
\begin{align}
 \mathcal L_{\rm teacher}(\theta)
 &=\mathbb E_{t\sim\mathrm{Unif}[0,1],\,\varphi\sim\nu_t}
 \left[\frac1N\left\|
 v_\theta(\mathcal T_t(\varphi),t)
 -\widehat v_t(\mathcal T_t(\varphi))\right\|_2^2\right].
 \label{eq:frgs:regression}
\end{align}
\end{widetext}
The network architecture can be chosen freely to suit the problem; for example, physical symmetries can be incorporated when appropriate.
In this work, we use a residual convolutional network conditioned on RG time, with translation symmetry and $\mathbb Z_2$ symmetry of $S_{t}$ imposed by construction.

Since the FRG solution directly supplies the velocity field $\widehat v_t(\mathcal T_t(\varphi))$ at each teacher input $\mathcal T_t(\varphi)$, supervised training requires no equilibrium sampling from the target distribution or at intermediate RG scales.
The proposal $\nu_t(\varphi)$ for selecting mean fields $\varphi$ can therefore be chosen freely, provided that the mapped inputs $\mathcal T_t(\varphi)$ cover a sufficiently broad region relevant to generation.
In practice, we use Gaussian-based proposals with adjustable widths, treating the spatially uniform component separately when needed. 
Implementation details are given in Appendix~\ref{ssec:frgs-app:generation-validation-details}.

After training, we fix the network and draw independent initial field configurations from the Gaussian reference $p_{\rm GS}$ at $t=1$.
We then integrate the learned ODE from $t=1$ to $t=0$, in the reverse RG direction:
\begin{align}
 \frac{d\phi_t}{dt}&=v_\theta(\phi_t,t),\\
 \phi_1&=\bm z\sim p_{\rm GS},
 \label{eq:frgs:generation-ode}
\end{align}
Since the learned ODE evolves each Gaussian input deterministically, independent inputs yield independent generated configurations.
In the following section, we examine the generated configurations and their physical observables.

\begin{figure*}[t]
 \centering
 \includegraphics[width=.85\textwidth]{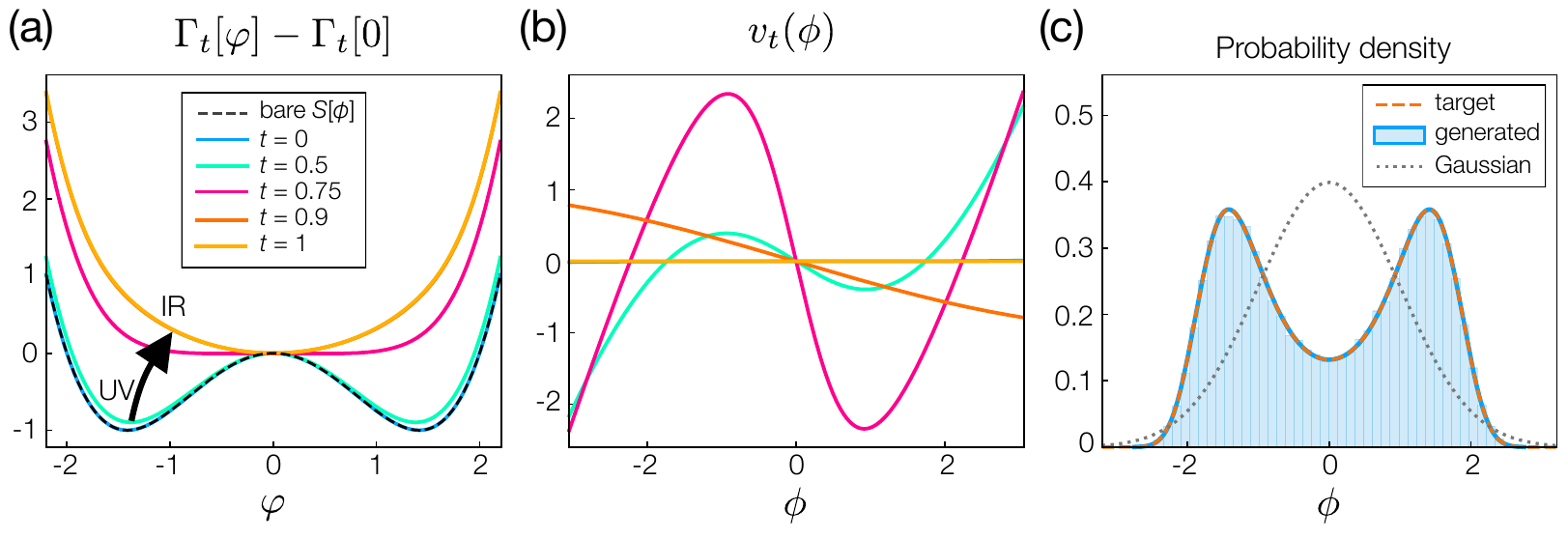}
 \caption{\textbf{FRG transport in zero-dimensional $\phi^4$ theory.}
 We use the zero-dimensional bare action $S[\phi]=r\phi^2/2+g\phi^4/4$ with $r=-2$ and $g=1$. Here, the original field $\phi$ and the mean field $\varphi$ are both real numbers.
 (a) Flow of the effective action $\Gamma_t[\varphi]-\Gamma_t[0]$ with RG time $t$.
 (b) Input--velocity relations $v_t(\phi)$ constructed directly from the mean field using Eqs.~\eqref{eq:frgs:teacher-input} and~\eqref{eq:frgs:teacher-velocity}.
 (c) Histogram of $100{,}000$ generated samples, compared with the target density $p(\phi)\propto e^{-S[\phi]}$.
 }
 \label{fig:frgs:0d-transport}
\end{figure*}

\section{Numerical validation of the FRG sampler}
\label{sec:frgs:numerics}

We now examine the applicability of the FRG-based sampler described above to lattice $\phi^4$ theories in up to two dimensions.
We demonstrate that supervised learning from FRG velocity teachers produces configurations that qualitatively capture the physics of interacting theories.
We first present a zero-dimensional benchmark, then apply the sampler to one- and two-dimensional $\phi^4$ theories.
In one and two dimensions, we assess the quality of the generated configurations by comparing their distributions and physical observables with reference results from MCMC.
Numerical settings and analysis methods are collected in Appendix~\ref{sec:frgs-app:appendix-numerics}.

\subsection{Zero-dimensional \texorpdfstring{$\phi^4$}{phi-four} theory}
\label{ssec:frgs:zero-dimensional}

We first benchmark the FRG-based sampler using the zero-dimensional double-well action $S[\phi]=r\phi^2/2+g\phi^4/4$, with $r=-2$, $g=1$.
In zero dimensions, $\phi\in\mathbb R$ is just a scalar, and the Wetterich equation~\eqref{eq:frgs:wetterich} reduces to a differential equation for a function of a single mean-field variable:
\begin{align}
 \partial_t\Gamma_t[\varphi]
 &=\frac12\frac{\partial_t R_t}{{\Gamma_t}''[\varphi]+R_t},\quad \Gamma_0[\varphi] =S[\varphi].
 \label{eq:frgs:0d-wetterich}
\end{align}
Here we use the exponential regulator $R_t=m^2/[\exp(m^2/\Lambda_t^2)-1]$ with reference mass $m$ and $\Lambda_t=\Lambda_{\rm UV}e^{-t/\tau}$.
We solve this equation numerically and obtain the map $\phi\mapsto v_t(\phi)$ from input--velocity pairs constructed by varying the mean field $\varphi$ according to Eqs.~\eqref{eq:frgs:teacher-input} and~\eqref{eq:frgs:teacher-velocity} (see Appendix~\ref{sec:frgs-app:appendix-numerics} for further details).
For this benchmark, we use this velocity during sample generation, without neural-network training.

Figure~\ref{fig:frgs:0d-transport}(a) and (b) show the effective-action flow and the corresponding velocity fields.
Figure~\ref{fig:frgs:0d-transport}(c) shows the distribution of samples generated by integrating the ODE $\partial_t\phi_t = v_t(\phi_t)$ backward from the Gaussian reference.
The generated distribution closely reproduces the bimodal target density obtained by direct quadrature.
This provides a direct numerical check of configuration generation from the effective action via the RG transport velocity.

\subsection{One-dimensional lattice \texorpdfstring{$\phi^4$}{phi-four} theory}
\label{ssec:frgs:one-dimensional}

We next examine data generation using a learned velocity field in the one-dimensional $\phi^4$ theory $S[\phi]=(\kappa/2)\sum_{\langle xy\rangle}(\phi_x-\phi_y)^2 + \sum_x(r\phi_x^2/2 + g\phi_x^4/4)$ on a periodic lattice with $L=100$ (see Eq.~\eqref{eq:frgs:lattice-action}).
We solve the FRG flow in LPA with $\kappa=g=1$ and train a separate time-dependent CNN for each of several values of $r$.
We note that varying $r$ changes the bare potential from a deep double well to a single well, allowing us to test whether the FRG sampler reproduces the corresponding field fluctuations.

\begin{figure*}[t]
 \centering
 \includegraphics[width=.85\textwidth]{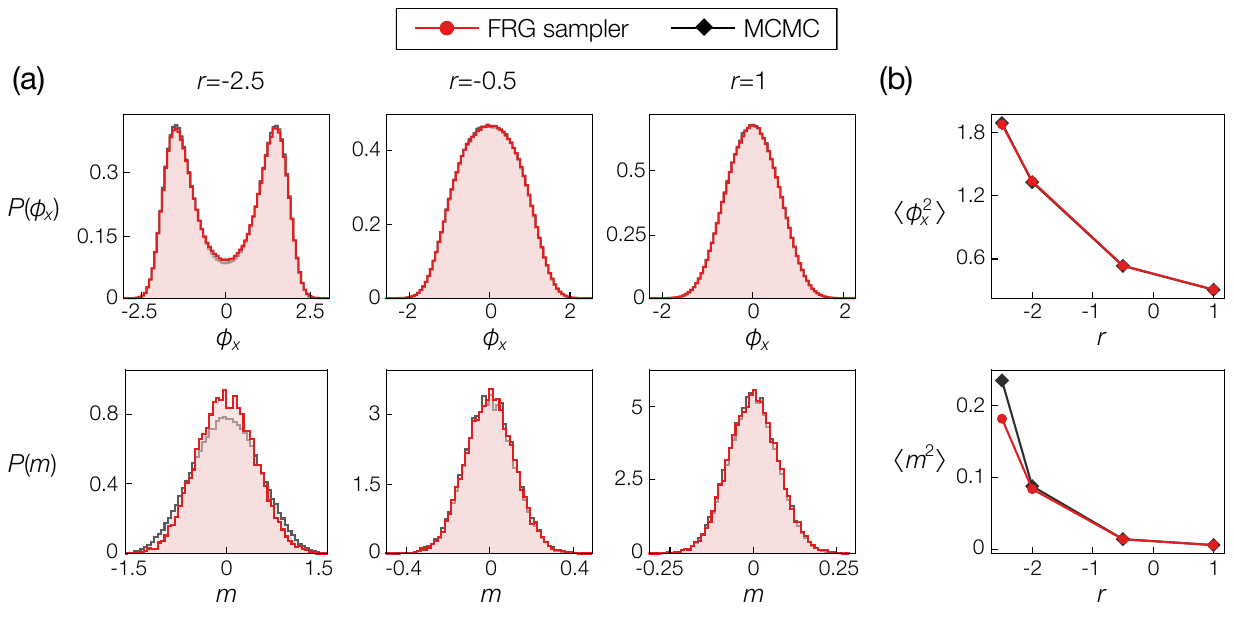}
 \caption{\textbf{Direct FRG sampling from $\phi^4$ theory on a $L=100$ chain.}
We use the lattice action~\eqref{eq:frgs:lattice-action} with $\kappa=g=1$.
(a) Histograms of the local field (top) and magnetization (bottom) from $16{,}384$ FRG-generated samples (red) and samples from independent MCMC runs (black).
Columns correspond to $r=-2.5,-0.5,1$, from left to right.
(b) Local second moment $\langle\phi_x^2\rangle$ (top) and magnetization second moment $\langle m^2\rangle$ (bottom) as functions of $r$.
Error bars, which show one standard error, are negligible; MCMC autocorrelations are taken into account (see Appendix~\ref{ssec:frgs-app:generation-validation-details}).}
 \label{fig:frgs:1d-comparison}
\end{figure*}

In Fig.~\ref{fig:frgs:1d-comparison}(a), we compare the distributions of the local field $\phi_x$ and the magnetization $m[\phi]=N^{-1}\sum_x\phi_x$ with independent MCMC references.
The sampler reproduces the change from a two-peaked local-field distribution to a single peak as the bare well becomes shallower.
The local second moment $\langle \phi_x^2\rangle$ in Fig.~\ref{fig:frgs:1d-comparison}(b) agrees well with MCMC. 
The corresponding magnetization variance $\langle m^2\rangle$ also agrees qualitatively with the MCMC result, showing a slightly larger discrepancy in the deep-well regime.
Starting from FRG-generated configurations reduces the number of sweeps required for MCMC relaxation over a broad range of parameters (Appendix~\ref{ssec:frgs:equilibration}).

\subsection{Two-dimensional \texorpdfstring{$\phi^4$}{phi-four} theory}
\label{ssec:frgs:two-dimensional}

To examine generation in higher dimensions, we use LPA$^\prime$ to follow the FRG flow of $\phi^4$ theory on a periodic 2D square lattice with $L=32$ and $\kappa=g=1$.
We vary $r$ to adjust the depth of the double well and train a separate CNN for each value of $r$.
Across this parameter range, the magnetization distribution changes from two well-separated peaks to a single peak, allowing us to test whether the same framework captures these different collective structures.

\begin{figure*}[t]
 \centering
 \includegraphics[width=.85\textwidth]{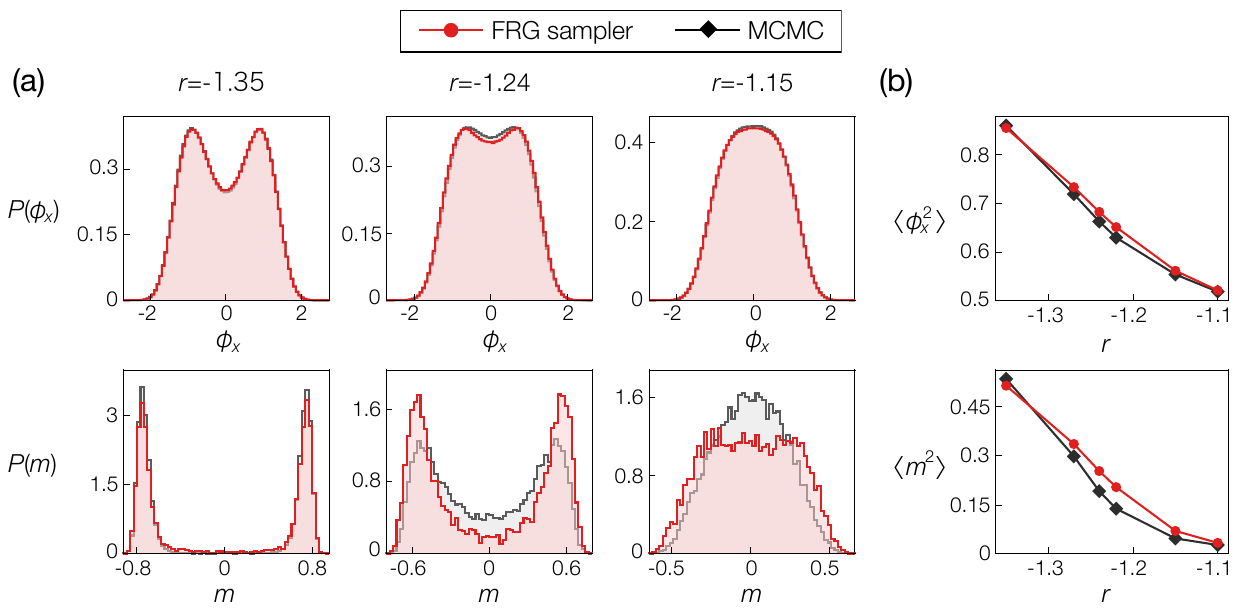}
 \caption{\textbf{Direct FRG sampling from $\phi^4$ theory on a $32\times32$ lattice.}
We use the lattice action~\eqref{eq:frgs:lattice-action} with $\kappa=g=1$.
(a) Histograms of the local field (top) and magnetization (bottom) from $8{,}192$ FRG-generated samples (red) and samples from independent MCMC runs (black).
Columns correspond to $r=-1.35,-1.24,-1.15$, from left to right.
(b) Local second moment $\langle\phi_x^2\rangle$ (top) and magnetization second moment $\langle m^2\rangle$ (bottom) as functions of $r$.
Error bars, which show one standard error, are negligible; MCMC autocorrelations are taken into account (see Appendix~\ref{ssec:frgs-app:generation-validation-details}).}
 \label{fig:frgs:2d32-comparison}
\end{figure*}

Figure~\ref{fig:frgs:overview}(b) and (c) shows representative configurations and their generation from Gaussian inputs.
In Fig.~\ref{fig:frgs:2d32-comparison} we compare the generated distributions and physical observables with independent MCMC references.
Again, the sampler qualitatively reproduces local and collective fluctuations, away from the transition.
On the other hand, near the transition $r=-1.24$, the quantitative discrepancy in collective fluctuations $m$ becomes more pronounced. 
As shown in Fig.~\ref{fig:frgs:2d32-comparison}(a), the generated magnetization distribution $P(m)$ has excess weight at large $|m|$.
Thus, improving the description of these collective fluctuations near the transition is an important direction, which we discuss in the next section.

\section{Construction of an exact sampler with FRG pretraining}
\label{sec:frgs:cnf}

In the previous section, we showed that the approximate FRG sampler reproduces the qualitative features of local fluctuations and of the magnetization distribution.
Still, it is desirable to construct an exact sampler to quantitatively examine physical systems, including systems near criticality.
In this section, we investigate how pretraining within the approximate FRG framework can improve the performance of a flow-based proposal for an exact neural sampler.

\subsection{Continuous normalizing flow and Metropolis correction}
\label{ssec:frgs:cnf-method}

In a normalizing flow (NF), one draws $z$ from a Gaussian reference distribution $p_{\rm GS}$ and then generates a configuration $\phi=T_\theta(z)$ through an invertible map $T_\theta$ \cite{rezende2015variational,papamakarios2021normalizing}.
The change-of-variables formula gives the log likelihood of a generated configuration $\phi\sim p_\theta$ as
\begin{equation}
 \ln p_\theta(\phi)= \left[\ln p_{\rm GS}(z)-\ln\left|\frac{\partial T_\theta(z)}{\partial z}\right|\right]_{z=T_\theta^{-1}(\phi)}.
\end{equation}
Here, $|\partial T_\theta(z)/\partial z|$ denotes the absolute value of the Jacobian determinant of the transformation $T_\theta$ at $z$.
Thus, if the network is designed so that the Jacobian determinant and the inverse map $T_\theta^{-1}$ can be computed, one can evaluate the density $p_\theta(\phi)$ at any generated configuration $\phi$.

In a continuous normalizing flow (CNF) \cite{chen2018neural}, one parametrizes the invertible transformation $T_\theta$ via the ODE defined by a velocity field $v_\theta(\phi,t)$. 
More specifically, a CNF generates new configurations by starting from the Gaussian reference $\phi_1\sim p_{\rm GS}$ and then integrating the ODE $d\phi_t/dt = v_\theta(\phi_t,t)$ in Eq.~\eqref{eq:frgs:generation-ode} from $t=1$ to $t=0$. 
In this continuous representation, the continuity equation implies that the time derivative of the log density along the trajectory is $-\nabla_\phi\cdot v_\theta(\phi_t,t)$. 
Integrating this relation gives the log likelihood of the generated configuration $\phi_0\sim p_\theta$ as
\begin{equation}
 \ln p_\theta(\phi_0)=\ln p_{\rm GS}(\phi_1) + \int_0^1 dt\,\nabla_\phi\cdot v_\theta(\phi_t,t).
 \label{eq:frgs:cnf-log-density}
\end{equation}

One of the advantages of the CNF is that the freedom in choosing the velocity field $v_\theta$ directly allows us to construct flexible transformations. 
Also, one can easily incorporate the symmetry of the theory into the CNF through appropriate design of $v_\theta$. 
These features have been exploited in CNFs for lattice field and gauge theory \cite{gerdes2023learning,singha2026scalable,bacchio2023learning,gerdes2025nonperturbative}.
Also, while CNFs incur computational costs from evaluating the divergence in Eq.~\eqref{eq:frgs:cnf-log-density} and integrating the ODE, ongoing efforts seek to reduce these costs through, e.g., more efficient network architectures or distillation into cheaper models \cite{gerdes2023learning,boffi2025flow,ai2026joint}.

Because NFs and CNFs provide the log likelihood of generated configurations, one can train the model parameters $\theta$ directly from the bare action $S[\phi]$ to bring the model distribution $p_\theta$ closer to the target $p_{\rm UV}(\phi)=e^{-S[\phi]}/Z$ \cite{wu2019solving,noe2019boltzmann,albergo2019flowbased}.
Specifically, one minimizes the loss
\begin{equation}
 \mathcal L(\theta)=\mathbb E_{\phi\sim p_\theta}\!\left[S[\phi]+\ln p_\theta(\phi)\right]
 =D_{\rm KL}(p_\theta\Vert p_{\rm UV})-\ln Z,
 \label{eq:frgs:reverse-kl-loss}
\end{equation}
where $D_{\rm KL}(p_\theta\Vert p_{\rm UV})$ is called the reverse KL divergence. 
Importantly, during training, the loss function $\mathcal L(\theta)$ can be estimated from configurations generated by the model, i.e., $\phi\sim p_\theta$. 
Thus, training requires neither equilibrium configurations from the target distribution nor knowledge of the partition function $Z$.
In a discrete NF, we differentiate the loss through the transformation $T_\theta$, while in a CNF, we differentiate $\mathcal L(\theta)$ through the generation ODE~\eqref{eq:frgs:generation-ode} defined by the velocity $v_\theta$.

After training, the model distribution $p_\theta$ can still deviate from the target distribution $p_{\rm UV}$, which makes the trained model an approximate sampler.
To correct this discrepancy, we fix the trained parameters $\theta$ and use $p_\theta$ as the proposal density in an independent Metropolis--Hastings (MH) sampler \cite{metropolis1953equation,hastings1970monte}.
More specifically, given the current configuration $\phi$, we draw $\phi'\sim p_\theta$ independently of $\phi$ and accept the proposed move from $\phi$ to $\phi'$ with probability
\begin{align}
    p_{\rm accept}(\phi\to\phi') = \min\left\{1, \frac{p_\theta(\phi)}{p_\theta(\phi')}\frac{e^{-S[\phi']}}{e^{-S[\phi]}}\right\}.\label{eq:frgs:accept_prob}
\end{align}
Since this update satisfies the detailed balance condition 
\begin{align}
    &p_{\rm UV}(\phi) p_\theta(\phi') p_{\rm accept}(\phi\to \phi')\nonumber\\
    &\quad= p_{\rm UV}(\phi') p_\theta(\phi) p_{\rm accept}(\phi'\to\phi),
\end{align}
the target distribution $p_{\rm UV}(\phi)=e^{-S[\phi]}/Z$ is invariant under the chain, provided that the proposal covers the support of the target.
At stationarity, each configuration in the chain has marginal distribution $p_{\rm UV}$.

In the MH sampler, the corrected chain based on Eq.~\eqref{eq:frgs:accept_prob} remains autocorrelated because rejected proposals repeat the current configuration.
Nevertheless, each proposal $\phi'\sim p_\theta$ is generated independently of the current configuration.
This can substantially reduce autocorrelation times compared with MCMC baselines when the proposal assigns sufficient probability mass to the main regions of the target and the importance weights vary little, i.e., when $p_\theta$ is sufficiently close to $p_{\rm UV}$.

\subsection{Mode collapse during reverse-KL training}
\label{ssec:frgs:mode-collapse}

\begin{figure}
    \centering
    \includegraphics[width=\columnwidth]{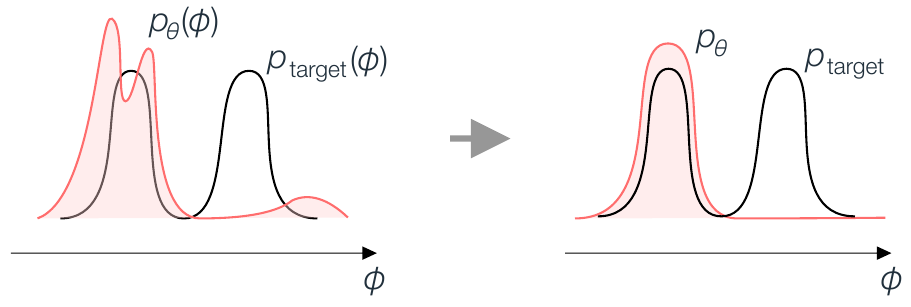}
    \caption{\textbf{Mode collapse during reverse-KL training of a normalizing flow.}
        Since training uses configurations generated by the current model $p_\theta$ (red), modes of the target distribution $p_{\rm target}$ (black) can be missed if the model rarely samples them.
    }
    \label{fig:frgs:mode-collapse}
\end{figure}

In principle, the framework of the normalizing flow described above is broadly applicable to sampling distributions defined by a given action $S[\phi]$.
In practice, however, we estimate the expectation in the reverse-KL objective using configurations drawn from the current model $p_\theta$. 
Therefore, regions that $p_\theta$ rarely samples provide little information to the estimate of the loss gradient.
As a result, when the target is multimodal and the initial model rarely visits one mode, as shown in Fig.~\ref{fig:frgs:mode-collapse}, training can continue to improve the fit in the modes it already visits while the neglected mode continues to receive little probability mass.
This problem, known as mode collapse, poses a serious challenge in training NFs regardless of the expressivity of the models \cite{nicoli2023detecting,hackett2025flowbased}.

A key way to prevent mode collapse and stabilize training is to ensure that the model $p_\theta$ has enough mode coverage from the outset by assigning sufficient probability mass to the main modes.
However, in a physical setup where only the microscopic action is given, typical UV configurations may be unavailable at the start of training, making mode coverage challenging to achieve.
As examined in the previous section, the FRG sampler can generate configurations that capture the main features of local fluctuations and of the magnetization distribution.
Below, we propose using the velocity teachers provided by the FRG sampling framework to pretrain a CNF, which can improve initial mode coverage before reverse-KL training.

\subsection{FRG pretraining and its effect on sampling efficiency}
\label{ssec:frgs:cnf-results}

We apply pretraining based on the FRG sampling framework to the CNF of Gerdes \textit{et al.} \cite{gerdes2023learning}.
We use the same two-dimensional $\phi^4$ theory on a periodic $32\times32$ lattice as in Sec.~\ref{ssec:frgs:two-dimensional} and choose $r=-1.24$, a coupling near the transition where the magnetization distribution of the approximate FRG sampler showed a pronounced quantitative discrepancy.
At this coupling, the second-moment correlation length estimated from the reference MCMC satisfies $\xi_{\rm 2nd}/L\simeq0.55$ (see Appendix~\ref{ssec:frgs-app:second-moment-correlation-length} for details), which requires the generative model to learn long-range correlations extending over about half the lattice side.

During pretraining, we learn the CNF velocity field $v_\theta(\phi,t)$ from the configuration and velocity pairs in Eqs.~\eqref{eq:frgs:lpa-teacher-input} and \eqref{eq:frgs:lpa-teacher-velocity}, computed from the LPA$^\prime$ ansatz $\widehat{\Gamma}_t[\varphi]$ for the effective action of the $\phi^4$ theory.
More specifically, we minimize the regression loss in Eq.~\eqref{eq:frgs:regression}.
After pretraining, we minimize the reverse-KL loss~\eqref{eq:frgs:reverse-kl-loss} for the bare action~\eqref{eq:frgs:lattice-action}, starting from the pretrained weights. 
For comparison, we use the same CNF architecture and Gaussian reference for reverse-KL training of both models, while we initially set $v_\theta=0$ for the CNF without pretraining.
We present the details of the training in Appendix~\ref{sec:frgs-app:appendix-numerics}.

\begin{table*}[t]
 \centering
 \caption{Independent MH performance with and without FRG pretraining after $21{,}000$ reverse-KL updates on a periodic $32\times32$ lattice at $r=-1.24$ with $\kappa=g=1$.
 For each CNF, we initialize $16$ chains from equilibrated MCMC configurations and use the first $32{,}768$ MH updates per chain, with no warm-up discarded.
 We integrate the CNF ODE with $50$ fourth-order Runge--Kutta steps and compute the ESS per proposal for $m^2$.
 The reference uses $10^6$ saved configurations from a separate MCMC ensemble.
 Uncertainties are one Monte Carlo standard error (Appendix~\ref{ssec:frgs-app:cnf-standard-errors}).
 The two corrected estimates of $\langle m^2\rangle$ lie slightly below the reference estimate.}
 \label{tab:frgs:cnf-efficiency}
 \begin{tabular}{@{}lccc@{}}
 \hline
 Sampler & Acceptance rate & ESS per proposal & $\langle m^2\rangle$ \\
 \hline
 No pretraining & $48.18\%$ & $0.141$ & $0.19524\pm0.00048$ \\
 FRG pretraining & $66.24\%$ & $0.294$ & $0.19492\pm0.00033$ \\
 Reference MCMC & -- & -- & $0.19619\pm0.00013$ \\
 \hline
 \end{tabular}
\end{table*}

In Fig.~\ref{fig:frgs:overview}(d), we compare the quality of the proposal distribution $p_\theta$ of the CNFs during reverse-KL training based on the importance effective sample size (ESS) ratio $\mathrm{ESS}_{\rm IS}$.
For $n$ proposals $\phi_i\sim p_\theta$ generated by the CNF, we define this ratio as
\begin{align}
    \mathrm{ESS}_{\rm IS} &= \frac{\left(\sum_{i=1}^n w_i\right)^2}{n\sum_{i=1}^n w_i^2},
    \qquad w_i = \frac{e^{-S[\phi_i]}}{p_\theta(\phi_i)}.
\end{align}
Within a few thousand updates, the pretrained model reaches the importance ESS ratio that the model without pretraining attains after $21{,}000$ updates.
On a single NVIDIA RTX PRO 6000 Blackwell Max-Q GPU, the FRG-based pretraining takes about $7$ minutes, while the $21{,}000$ reverse-KL updates take about $4$ hours. 
Thus, in this setup, pretraining substantially reduced the total training time required to reach a comparable importance ESS ratio, even after accounting for the time spent on pretraining.

The left plot in Fig.~\ref{fig:frgs:overview}(e) shows the magnetization distributions estimated from CNF proposals after $21{,}000$ reverse-KL updates.
One can see that pretraining improves the magnetization distribution, bringing both peaks and the intervening valley closer to the reference MCMC distribution.

The benefits of FRG pretraining also extend to the efficiency of estimating physical observables.
The right plot in Fig.~\ref{fig:frgs:overview}(e) shows the magnetization distributions obtained from the exact samplers constructed using the independent MH correction described in Sec.~\ref{ssec:frgs:cnf-method}.
In this setup, both samplers, i.e., MH-corrected CNFs with and without pretraining, reproduce the magnetization distribution $P(m)$ well.
As summarized in Table~\ref{tab:frgs:cnf-efficiency}, FRG pretraining appreciably improves the independent MH acceptance rate and effective sample size for $m^2$, while the CNFs' estimates of $\langle m^2\rangle$ lie slightly below the MCMC reference estimate.

\section{Discussion}
\label{sec:frgs:discussion}

We have developed an RG-based framework for learning generative samplers directly from the microscopic action using information supplied by FRG calculations.
At each RG scale, the Legendre correspondence gives both a field input and its transport velocity from the same mean field, without solving an inverse Legendre problem for each pair.
This explicit teacher construction turns velocity learning into stable and efficient supervised regression without the need for equilibrium training configurations.
It thereby makes the physical information contained in the scale-dependent effective actions available for learning generative transport in generic interacting field theories.

In the zero-dimensional benchmark, we directly validate the construction from the effective action to the transport velocity and configuration generation.
Importantly, the numerical demonstrations show that even LPA and LPA$^\prime$ provide sufficient information to generate configurations that capture the qualitative physics of interacting theories in higher dimensions.
In one and two dimensions, samplers based on simple CNNs reproduce local fluctuations and qualitative changes in the magnetization distribution.

The same FRG velocity teachers also provide an effective initialization for a CNF that serves as the proposal model in an independent MH sampler.
In the $32\times32$ benchmark near the transition, pretraining significantly reduced the number of reverse-KL updates needed to reach a comparable importance ESS ratio.
At a fixed number of reverse-KL updates, pretraining also roughly doubled the effective sample size per proposal for $m^2$ after MH correction (Table~\ref{tab:frgs:cnf-efficiency}).

An important next step is to understand how the accuracy of direct generation and the benefits of FRG pretraining change as the lattice size increases.
The cost of training flows on larger lattices is a related challenge \cite{deldebbio2021efficient,abbott2023aspects}.
As shown in Appendix~\ref{sec:frgs-app:large-lattice}, for direct generation in the two-dimensional $\phi^4$ model, deviations in the magnetization distribution become more pronounced near the phase transition, and the overestimate of $\langle m^2\rangle$ at $r=-1.24$ increases from $L=32$ to $L=64$.
For the CNF, FRG pretraining improved the importance ESS ratio on the $64\times64$ lattice, although the improvement was smaller than in the $32\times32$ benchmark.
One possible direction is to incorporate more accurate approximations, such as higher-order derivative or vertex expansions \cite{canet2003nonperturbative,blaizot2006nonperturbative,dupuis2021the}, for solving the FRG flow equation.

One can also reduce the cost of learning long-wavelength fluctuations by exploiting the multiscale structure of the data distribution
\cite{guth2022wavelet,marchand2023multiscale,cotler2023renormalizing,sheshmani2025renormalization,singha2026scalable,masuki2025generative}.
In RG flow matching, successive coarse graining represents the remaining long-wavelength modes on coarser lattices, allowing local models to describe structures extending over large distances in the original system \cite{guth2022wavelet,masuki2026renormalization,masuki2025generative}.
Related lattice-field applications use coarse-lattice ensembles as reference distributions or learn transformations that generate fine-lattice configurations from coarse ones \cite{albandea2024coarser,efthymiou2019superresolving,bauer2025superresolving}.
Combining such a construction with explicit FRG teachers could supply the framework for scalable generative samplers.

Lastly, the framework may also help alleviate topological freezing, a persistent difficulty in sampling systems with distinct topological sectors \cite{schaefer2011critical,luscher2011lattice,kanwar2020equivariant}.
In the periodic one-dimensional XY model, for example, local MCMC updates can have difficulty moving between winding sectors at strong coupling \cite{cosco2021topologically}.
In Appendix~\ref{sec:frgs-app:appendix-rotor}, we discuss how the FRG-based framework developed here can be extended to this model by an auxiliary-field formulation \cite{stratonovich1957method,hubbard1959calculation}.
In the numerical example, we find that the FRG transport brings the winding-number distribution closer to the reference than the Gaussian baseline does.

\begin{acknowledgments}
    We thank Shinichi Nakajima, Yang-yang Tan, and Lingxiao Wang for fruitful discussions.
    K.M. acknowledges support from JSPS KAKENHI Grant No.~24KJ0898. Y.A. acknowledges support from JST FOREST Program (Grant No. JPMJFR222U), JST CREST (Grant No. JPMJCR23I2), and JST Moonshot Research and Development Program (Grant No. JPMJMS256J).
\end{acknowledgments}

\appendix
\renewcommand{\thesection}{1.\Alph{section}}
\renewcommand{\thesubsection}{\thesection.\arabic{subsection}}
\makeatletter
\renewcommand{\p@subsection}{}
\renewcommand{\theequation@prefix}{\Alph{section}}
\makeatother

\section{Derivations of the FRG transport construction}
\label{sec:frgs-app:appendix-theory}

\subsection{Legendre correspondence and field maps}
\label{ssec:frgs-app:legendre-maps}

We follow the notation of the main text, using $\phi$ for the rescaled transport field and $\varphi$ for the mean field.
To distinguish the unrescaled Wilsonian field in the derivation, we denote it by $\chi=K_t^{1/2}\phi$ and write its interaction as $V_{{\rm eff},\Lambda_t}[\chi]$.
We write the convolution covariance as
\begin{align}
 B_t&=(I-K_t)G_0.
 \label{eq:frgs-app:cutoffs}
\end{align}
Expanding the Gaussian in Eq.~\eqref{eq:frgs:convolution} gives
\begin{align}
 V_{{\rm eff},\Lambda_t}[\chi]
 &=\frac12\chi^{\mathsf T}B_t^{-1}\chi
       -\widetilde W_t[B_t^{-1}\chi]+c_t,\\
 c_t&=\frac12\ln\det(2\pi B_t).
 \label{eq:frgs-app:app-convolution-legendre}
\end{align}
Here, the Legendre dual of $\widetilde W_t$ is $F_t[\varphi]=\Gamma_t[\varphi]+\frac12\varphi^{\mathsf T}R_t\varphi$.
Substituting $\widetilde W_t[J]=\sup_{\varphi}\{J^{\mathsf T}\varphi-F_t[\varphi]\}$ and using $R_t=B_t^{-1}-G_0^{-1}$ yields
\begin{align}
 V_{{\rm eff},\Lambda_t}[\chi]
 &=\min_{\varphi}\left\{\Gamma_t^I[\varphi]
    +\frac12(\varphi-\chi)^{\mathsf T}B_t^{-1}(\varphi-\chi)\right\}+c_t.
 \label{eq:frgs-app:app-unrescaled-legendre}
\end{align}
Replacing $\chi$ by $K_t^{1/2}\phi$, we obtain the rescaled Legendre relation in Eq.~\eqref{eq:frgs:legendre} of the main text.

The minimizing mean field $\varphi_*$ satisfies the stationary condition
\begin{align}
 \frac{\delta\Gamma_t[\varphi_*]}{\delta\varphi_*}+R_t\varphi_*
   &=B_t^{-1}K_t^{1/2}\phi,\\
 K_t^{1/2}\phi
   &=\varphi_*+B_t\frac{\delta\Gamma_t^I[\varphi_*]}{\delta\varphi_*}.
 \label{eq:frgs-app:app-stationarity}
\end{align}
The second equality gives the field map in Eq.~\eqref{eq:frgs:field-map} of the main text.
By differentiating the minimized expression with respect to $\phi$, we also obtain the gradient relation in Eq.~\eqref{eq:frgs:gradient-map}; terms involving the derivative of the minimizing field vanish by the stationary condition.
Combining these relations with Eq.~\eqref{eq:frgs:exact-velocity}, we obtain the teacher formulas in Eqs.~\eqref{eq:frgs:teacher-input} and~\eqref{eq:frgs:teacher-velocity} of the main text.

\subsection{Equivalence of the Polchinski and Wetterich flows}
\label{ssec:frgs-app:polchinski-wetterich-relation}

The modified Legendre relation also connects the exact flow equations \cite{morris1994the,morris2005equivalence}.
To keep the field-rescaling contribution separate, we work at fixed unrescaled field $\chi$ and set $g_t=\delta V_{{\rm eff},\Lambda_t}[\chi]/\delta\chi$.
Differentiating the Gaussian convolution, we obtain
\begin{align}
 \left.\partial_t V_{{\rm eff},\Lambda_t}[\chi]\right|_{\chi}
 &=\frac12\operatorname{Tr}\!\left[
   (\partial_t B_t)\bigl(V_{{\rm eff},\Lambda_t}^{(2)}[\chi]-g_tg_t^{\mathsf T}\bigr)\right].
 \label{eq:frgs-app:app-polchinski-flow}
\end{align}
This is the Polchinski flow~\eqref{eq:frgs:polchinski} written in terms of the RG time $t$.
When we differentiate Eq.~\eqref{eq:frgs-app:app-unrescaled-legendre} at fixed $\chi$, terms involving $\partial_t\varphi_*$ vanish by the stationary condition.
Using $g_t=B_t^{-1}(\chi-\varphi_*)$, we then obtain
\begin{align}
 \left.\partial_t V_{{\rm eff},\Lambda_t}[\chi]\right|_{\chi}
 &=\left.\partial_t\Gamma_t[\varphi_*]\right|_{\varphi_*}
   -\frac12g_t^{\mathsf T}(\partial_t B_t)g_t \nonumber\\
 &\quad +\frac12\operatorname{Tr}(B_t^{-1}\partial_t B_t).
 \label{eq:frgs-app:app-flow-envelope}
\end{align}
Here $\partial_t(B_t^{-1})=-B_t^{-1}(\partial_t B_t)B_t^{-1}=\partial_t R_t$ and $\partial_t c_t=\frac12\operatorname{Tr}(B_t^{-1}\partial_t B_t)$.
The trace term in Eq.~\eqref{eq:frgs-app:app-flow-envelope} comes from the normalization of the Gaussian convolution.
Combining the two expressions for the time derivative, we find that the terms quadratic in $g_t$ cancel.

To simplify the remaining terms, we use the unrescaled Hessian identity
\begin{align}
 V_{{\rm eff},\Lambda_t}^{(2)}[\chi]
 &=B_t^{-1}-B_t^{-1}(\Gamma_t^{(2)}[\varphi_*]+R_t)^{-1}B_t^{-1}.
\end{align}
The first term cancels the normalization derivative, and we obtain
\begin{align}
 \left.\partial_t\Gamma_t[\varphi_*]\right|_{\varphi_*}
 &=\frac12\operatorname{Tr}\!\left[
   (\partial_t B_t)\bigl(V_{{\rm eff},\Lambda_t}^{(2)}[\chi]-B_t^{-1}\bigr)\right]\nonumber\\
 &=\frac12\operatorname{Tr}\!\left[
   \partial_t R_t\bigl(\Gamma_t^{(2)}[\varphi_*]+R_t\bigr)^{-1}\right],
 \label{eq:frgs-app:app-matched-wetterich}
\end{align}
which is the Wetterich equation in Eq.~\eqref{eq:frgs:wetterich} of the main text.

\section{Numerical implementation}
\label{sec:frgs-app:appendix-numerics}

We first derive the lattice flow equations and describe how we solve them and construct the transport cutoff.
We then give the training and evaluation settings for direct FRG sampling and for the Metropolis-corrected CNF.

\subsection{\texorpdfstring{LPA and LPA$^\prime$ for lattice $\phi^4$ theory}{LPA and LPA' for lattice phi4 theory}}
\label{ssec:frgs-app:lattice-phi4}

For the ansatz~\eqref{eq:frgs:lpa}, the Hessian is diagonal in momentum space on a uniform mean field $\varphi_x=\rho$.
By inverting the regularized Hessian, we obtain the propagator
\begin{align}
 \mathcal G_t(q;\rho)
 &=\left[Z_t\varepsilon(q)+R_t(q)+U_t''(\rho)\right]^{-1}.
 \label{eq:frgs-app:lattice-propagator}
\end{align}
The trace in the Wetterich equation then reduces to a momentum sum, from which we obtain the potential flow in Eq.~\eqref{eq:frgs:lpa-flow} of the main text.
To obtain the running gradient coefficient, we differentiate the Wetterich equation twice with respect to the mean field.
Using the local three- and four-point vertices, we obtain
\begin{widetext}
\begin{align}
 \partial_t\widehat\Gamma_t^{(2)}(p;\rho)
 &=\frac{[U_t'''(\rho)]^2}{N}\sum_q
   \partial_t R_t(q)\mathcal G_t(q;\rho)^2\mathcal G_t(q+p;\rho)
   -\frac{U_t''''(\rho)}{2N}\sum_q\partial_t R_t(q)\mathcal G_t(q;\rho)^2.
 \label{eq:frgs-app:lattice-two-point-flow}
\end{align}
\end{widetext}
The second term is independent of the external momentum, so it cancels when we subtract the flow at $p=0$.
Dividing the difference by $\varepsilon_{\min}$, averaging over lattice directions, and evaluating at $\rho_{0,t}$, we obtain the flow of $Z_t$ in Eq.~\eqref{eq:frgs:lpa-prime-z-flow} of the main text.
For the regulator~\eqref{eq:frgs:lpa-regulator}, $\partial_t R_t$ includes the running of $Z_t$, so we solve the projected flow equation implicitly for $\partial_t Z_t$.

On the infinite lattice, we replace the normalized momentum sum by the Brillouin-zone integral in Eq.~\eqref{eq:frgs:momentum-sum-limit}.
The potential flow becomes
\begin{align}
 \partial_t U_t(\rho)
 &=\frac12\int_{\mathcal B}\frac{d^dq}{(2\pi)^d}
 \frac{\partial_t R_t(q)}{Z_t\varepsilon(q)+R_t(q)+U_t''(\rho)}.
 \label{eq:frgs-app:lattice-potential-flow}
\end{align}
Since the external momentum is continuous and $\varepsilon(p\hat e_1)=p^2+O(p^4)$ for $\kappa=1$, the gradient projection is
\begin{widetext}
\begin{align}
 \partial_t Z_t
 &=\frac{[U_t'''(\rho_{0,t})]^2}{2}
 \left.\frac{\partial^2}{\partial p^2}
 \int_{\mathcal B}\frac{d^dq}{(2\pi)^d}\,
 \partial_t R_t(q)\mathcal G_t(q;\rho)^2\mathcal G_t(q+p\hat e_1;\rho)
 \right|_{p=0,\,\rho=\rho_{0,t}}.
 \label{eq:frgs-app:lattice-z-projection}
\end{align}
\end{widetext}
The factor $1/2$ converts the second derivative into the coefficient of $p^2$.
The infinite-lattice calculation uses this projection, whereas the finite-lattice calculations use the difference at the smallest nonzero momentum in Eq.~\eqref{eq:frgs:lpa-prime-z-flow}; both retain the microscopic lattice dispersion.

We solve the potential flow~\eqref{eq:frgs:lpa-flow} and, for LPA$^\prime$, the projection~\eqref{eq:frgs:lpa-prime-z-flow} on a finite field interval.
During integration, we subtract the field-independent part of the potential.
We use the exponential regulator~\eqref{eq:frgs:lpa-regulator}, with $\Lambda_t=\Lambda_{\rm UV}e^{-t/\tau}$, and the matching transport cutoff
\begin{align}
 K_t(\bm k)&=\frac{R_t(\bm k)}{A(\bm k)+R_t(\bm k)}
 =\frac{Z_t k_t^{\rm b}(\bm k)}{1+(Z_t-1)k_t^{\rm b}(\bm k)},
 \label{eq:frgs-app:numerical-cutoff}\\
 k_t^{\rm b}(\bm k)&=\exp[-A(\bm k)/\Lambda_t^2].
\end{align}
Here $A(\bm k)=\varepsilon(\bm k)+m^2=G_0(\bm k)^{-1}$, as in the main text.
For $Z_t=1$, this reduces to the heat cutoff. When $Z_t$ runs, we include its contribution to both $\partial_t R_t$ and $\partial_t K_t$; the latter is given by
\begin{align}
 \partial_t K_t(\bm k)
 &=\frac{K_t(\bm k)[1-K_t(\bm k)]}{\tau}
 \left[\eta_t-\frac{2x_t(\bm k)}{1-e^{-x_t(\bm k)}}\right],
 \label{eq:frgs-app:cutoff-time-derivative}\\
 x_t(\bm k)&=A(\bm k)/\Lambda_t^2,\\
 \eta_t&=\tau\partial_t\ln Z_t.
\end{align}
The cutoff decreases when the bracket is negative; this condition is satisfied by the two-dimensional flows used for generation.
The UV initial conditions are $U_0=U_{\rm UV}$ and $Z_0=1$ at a finite regulator strength.
We normalize the RG time interval to $[0,1]$ by choosing the IR endpoint as specified below.

\begin{table*}[t]
 \centering
 \caption{FRG and sampling settings for the lattice demonstrations. The bare quadratic coefficient is $r=a$ in the code and figures, and $\kappa=g=1$ throughout.}
 \label{tab:frgs-app:numerical-settings}
 \begin{tabular}{lll}
 \hline
 & One dimension & Two dimensions\\
 \hline
 Lattice size & $L=100$ & $L=32,64$\\
 FRG approximation & LPA & LPA$^\prime$\\
 Squared reference mass $m^2$ & $4\sin^2(4\pi/100)$ & $1/16$\\
 UV cutoff & $K_0(\pi)=0.99$ & $K_0(\pi,\pi)=0.99$\\
 IR cutoff & $K_1(0)=10^{-4}$ & $K_1(0)=10^{-4}$\\
 Generated configurations & $16{,}384$ & $8192$\\
 \hline
 \end{tabular}
\end{table*}
For the square lattice, the UV condition is $\Lambda_{\rm UV}^2=(8+m^2)/[-\ln(0.99)]$.
The corresponding one-dimensional condition uses $A(\pi)=4+m^2$.

We resolve the one-dimensional potential on a finite field interval and refine the field and time resolutions before proposal calibration.
For the two-dimensional LPA$^\prime$ flow, we evolve $\ln[U_t''(\rho)+R_t(0)]$ and $\ln Z_t$ on the nonnegative field interval and extend the potential by $\mathbb Z_2$ symmetry.
We impose the symmetry boundary condition at the origin and use the bare-field prescription $U_t''(\rho_{\max})=U_{\rm UV}''(\rho_{\max})$ at the outer boundary $\rho_{\max}$.
We reconstruct $U_t'$ and potential differences by interpolating the gap with a shape-preserving scheme and integrating with respect to the field.
For interpolation in RG time, we use the saved logarithmic variables.
At finite volume, we use Eq.~\eqref{eq:frgs:lpa-prime-z-flow} with $d=2$ and retain the dependence of $\partial_t R_t$ on $\partial_t Z_t$ when solving the projected flow implicitly.
Table~\ref{tab:frgs-app:flow-resolution} lists the field and time resolutions used for the one- and two-dimensional flows.
\begin{table*}[t]
 \centering
 \caption{\textbf{Numerical resolutions for the lattice FRG flows.}
 We represent the one-dimensional potential by an even Chebyshev expansion and solve the two-dimensional flow on a grid of nonnegative field values.}
 \label{tab:frgs-app:flow-resolution}
 \begin{tabular}{lll}
 \hline
 & One dimension & Two dimensions, $L=32,64$\\
 \hline
 Field interval & $[-\rho_{\max},\rho_{\max}]=[-6,6]$ & $[0,\rho_{\max}]=[0,5]$\\
 Field resolution & Degree $128$ or $256$ & $1025$ grid points\\
 Saved RG times & $1001$ & $1601$\\
 Relative tolerance & $10^{-8}$ & $10^{-10}$\\
 Absolute tolerance & $10^{-10}$ & $10^{-12}$\\
 Maximum integration step & $\Delta t=0.01$ & $\Delta\ln(\Lambda_{\rm UV}/\Lambda)=0.02$\\
 \hline
 \end{tabular}
\end{table*}
In one dimension, we use Chebyshev degree $256$ at $r=-2.5$ and $128$ otherwise.

For Fig.~\ref{fig:frgs:infinite-lattice-minimum-flows}, we solve the flows on the infinite square lattice.
The calculations use $r=-1.35,-1.24,-1.15,-1.10$, $m^2=1/16$, and the same UV initialization.
The momentum sums are replaced by Brillouin-zone integrals and the gradient coefficient follows Eq.~\eqref{eq:frgs-app:lattice-z-projection}.
The curves are computed using $513$ field points on $0\leq\rho\leq5$ and momentum quadrature of order $16$.
We locate the minimum by comparing the potential at all stationary points and interval boundaries.
We show all curves down to the common scale $\Lambda=0.055$.
We checked the distinction between vanishing and nonzero minima by continuing the flows to $\Lambda\simeq0.0428$ and by refining the field grid to $1025$ points at $r=-1.35$.
The solver uses a stiff BDF integrator, switching to an implicit BDF2 evolution of the logarithmic relative gap $\ln[(U_t''(\rho)+R_t(0))/R_t(0)]$ for the ordered LPA$^\prime$ flows in the deep IR.

\subsection{Direct FRG sampling}
\label{ssec:frgs-app:generation-validation-details}

In zero dimensions, we evaluate the velocity field directly from the FRG solution. For the lattice benchmarks, we train a CNN on FRG teacher pairs.

\subsubsection{Zero-dimensional benchmark}

For the benchmark in Fig.~\ref{fig:frgs:0d-transport}, we solve the Wetterich equation from $\Gamma_0=S$ with $r=-2$ and $g=m=1$.
We use the heat cutoff $K_t=\exp(-m^2/\Lambda_t^2)$ with $G_0^{-1}=m^2$ and $\Lambda_t=\Lambda_{\rm UV}e^{-t/\tau}$, where $\Lambda_{\rm UV}=100$ and $\tau=0.17$.
We represent the even potential by a Chebyshev expansion of maximum degree $128$ on $|\varphi|\leq4$ and save it at $1001$ RG times.
At the field boundaries, we use the bare curvature $S''(\pm4)$ in place of $\Gamma_t''(\pm4)$ in the flow.
We integrate the Wetterich equation using the backward differentiation formula (BDF) method in SciPy's \texttt{solve\_ivp} \cite{virtanen2020scipy}, with relative and absolute tolerances of $10^{-10}$ and $10^{-12}$, respectively, and a maximum step of $0.01$.

To evaluate the velocity field along a trajectory, we invert the scalar field map at each field value.
With $\partial_t K_t=-2m^2K_t/(\tau\Lambda_t^2)$, the velocity field in Eq.~\eqref{eq:frgs:teacher-velocity} reduces to
\begin{align}
 v_t(\phi) &= \frac{K_t^{1/2}}{\tau\Lambda_t^2}\frac{d\Gamma_t^I[\varphi]}{d\varphi}.
 \label{eq:frgs:heat-teacher}
\end{align}
For the histogram in Fig.~\ref{fig:frgs:0d-transport}(c), we use the transport ODE to map the bin edges at $t=0$ back to the Gaussian reference at $t=1$.
We then count $100{,}000$ independent Gaussian draws in the resulting bins.

We also obtain the generated density from the transport Jacobian and compare its cumulative distribution function with the target obtained by quadrature of the microscopic weight.
The maximum difference is $2.64\times10^{-5}$ over $401$ Gaussian quantiles with probabilities between $10^{-5}$ and $1-10^{-5}$.
Increasing the Chebyshev degree to $160$ changes the final quantiles by at most $1.8\times10^{-8}$.

\subsubsection{Teacher pairs on lattices}

The field map in Eq.~\eqref{eq:frgs:lpa-teacher-input} gives the field input $\mathcal T_t(\varphi)$ for a proposed mean field $\varphi$.
Its factor $K_t^{-1/2}$ can amplify numerical errors in modes with small $K_t$.
We retain modes with $K_t(\bm k)>\epsilon_{\rm RG}$, where $\epsilon_{\rm RG}=10^{-4}$.

We draw mean fields from Gaussian-based proposals of the form $\varphi=K_t^{1/2}C_t z$, with $z\sim p_{\rm GS}$ and a width operator $C_t$ diagonal in momentum space.
The scalar width $s_t$ is the common diagonal entry of $C_t$, with the uniform mode treated separately in two dimensions.
To choose $s_t$, we compare the Fourier power of the mapped inputs with that of the Gaussian reference.
We estimate the ratios $\mathbb E\big[|[\mathcal T_t(\varphi)]_{\bm k}|^2\big]/G_0(\bm k)$ from pilot draws of the mean field, using orthonormal Fourier modes in the numerator.
We adjust $s_t$ to bring the $90$th percentile of these ratios over the retained modes toward one, excluding the uniform mode in two dimensions.
During training, we mix widths $0.85s_t$, $s_t$, and $1.15s_t$ and require $|\varphi_x|\leq\rho_{\max}$ at every site.

When the uniform mode is retained in two dimensions, we draw a target magnetization from a centered Gaussian with variance
\begin{align}
 \sigma_{m,t}^2&=\frac{G_0(0)}{N}+K_t(0)\max(0,-r/g).
 \label{eq:frgs-app:zero-proposal}
\end{align}
With the nonzero modes fixed, we use bisection to find the uniform shift that gives the target magnetization after applying the field map.
The mapped magnetization varies monotonically with the shift because $U_t''(\varphi_x)+R_t(0)>0$ over the field interval.
We reject targets that cannot be reached within the allowed field range.

We estimate this variance by modeling the UV magnetization as a symmetric Gaussian mixture with component means at the bare-potential minima $\pm\sqrt{\max(0,-r/g)}$ and common variance $G_0(0)/N$.
RG diffusion attenuates the component means by a factor of $\sqrt{K_t(0)}$ and preserves the component variance, so the Gaussian proposal matches the second moment of the diffused mixture.
This prescription samples both signs and the central region of the order parameter.
We calibrate the proposal using only the field inputs supplied by FRG.

For each teacher pair, we replace the input components outside the retained modes with those of an independent draw from the Gaussian reference and set the corresponding velocity components to zero.
With $\Pi_t$ the projector onto the retained modes, the training pairs are
\begin{align}
 \widetilde\phi
 &=\Pi_t\mathcal T_t(\varphi)+(I-\Pi_t)z',
 \label{eq:frgs-app:mode-replacement}\\
 \widetilde v_t
 &=\Pi_t\widehat v_t(\mathcal T_t(\varphi)),\\
 z'&\sim p_{\rm GS}.
\end{align}
We use the resulting pairs in the regression objective~\eqref{eq:frgs:regression}.

\subsubsection{CNN training and configuration generation}

The velocity network is a residual CNN \cite{he2016deep} with periodic convolutions, unit stride, and a $64$-component sinusoidal time embedding.
We impose $\mathbb Z_2$ oddness through $v_\theta(\phi,t)=[f_\theta(\phi,t)-f_\theta(-\phi,t)]/2$.
At each training update, we draw four RG times uniformly from $[0,1]$ and construct new teacher pairs from $32$ mean fields at each time.
We keep the proposal fixed after calibration.
We use Adam \cite{kingma2015adam} with seed $123$ and clip the gradient norm at $10$.
Table~\ref{tab:frgs-app:training-settings} summarizes the architecture and optimization settings for each dimension.

\begin{table*}[t]
 \centering
 \caption{CNN and optimization settings. Each size and bare coupling is trained separately.}
 \label{tab:frgs-app:training-settings}
 \begin{tabular}{lll}
 \hline
 & One dimension & Two dimensions\\
 \hline
 Hidden channels & $32$ & $32$\\
 Residual layers & $25$ & $16$\\
 Kernel size & $5$ & $5\times5$\\
 Receptive-field extent & $101$ & $65\times65$\\
 Adam updates & $100{,}000$ & $110{,}000$\\
 Initial learning rate & $10^{-3}$ & $10^{-3}$\\
 Updates at initial rate & $90{,}000$ & $100{,}000$\\
 Final cosine decay & $10^{-4}\to10^{-5}$ & $10^{-4}\to10^{-5}$\\
 Decay updates & $10{,}000$ & $10{,}000$\\
 \hline
 \end{tabular}
\end{table*}
The receptive field covers the full periodic lattice in these demonstrations.
For the two-dimensional runs, we draw an independent validation set containing $64$ configurations at each of $41$ equally spaced times, using seed $2026110303$.
We evaluate the validation error every $1000$ updates and generate configurations using the network obtained after the prescribed number of updates.

We draw independent initial fields $\phi_1\sim p_{\rm GS}$.
From each initial field, we integrate the generation ODE~\eqref{eq:frgs:generation-ode} backward from $t=1$ to $t=0$ using the fourth-order Runge--Kutta method.
The generated microscopic configuration is $\phi^{\rm gen}=\phi_0$.
Table~\ref{tab:frgs-app:numerical-settings} gives the finite cutoffs used at the endpoints of the normalized RG time.

For each step-size comparison, we use the same $128$ Gaussian initial fields at both step sizes.
We test $200$, $400$, $800$, and $1600$ steps in one dimension, or $512$, $1024$, $2048$, and $4096$ steps in two dimensions, as needed.
We select the finer discretization when the relative root-mean-square difference between the fields is below $1\%$ and the relative change in $\langle m^2\rangle$ is below $2\%$.
Table~\ref{tab:frgs-app:numerical-settings} gives the generated ensemble sizes.

\subsubsection{Observables and MCMC references}

We compare the magnetization $m[\phi]=N^{-1}\sum_x\phi_x$, its second and absolute moments, and the local second moment $N^{-1}\sum_x\phi_x^2$.
For local-field histograms, we bin the site values within each configuration and then average the histograms across configurations.
We compute standard errors for generated observables and histograms across independent configurations.
For MCMC references, we estimate errors from blocks of saved draws within each chain \cite{flyvbjerg1989error}.
Moment plots show one standard error.
Lines connecting parameter values are visual guides.

We generate independent reference ensembles with local Metropolis updates and cluster updates of the embedded signs.
We monitor between-chain agreement and effective sample sizes for the magnetization second moment, local second moment, and lowest nonzero-mode power \cite{vehtari2021ranknormalization}.
For the two-dimensional references, we require $\widehat R<1.02$, bulk effective sample size above $500$, and tail effective sample size above $200$.

The one-dimensional references contain $16$ chains.
At $r=-2.5,-2$, we discard $20{,}000$ equilibration sweeps and save $10{,}000$ configurations per chain, separated by $20$ sweeps.
At $r=-0.5,1$, we discard $5000$ equilibration sweeps and save $1000$ configurations per chain, separated by five sweeps.
The $L=32$ references contain $16$ chains, with $5000$ hybrid equilibration sweeps and $1000$ saved configurations per chain, separated by five hybrid sweeps at each coupling.

For the $L=64$ comparisons at $r=-1.35$, $-1.24$, and $-1.15$, each reference contains $32$ chains with $10{,}000$ hybrid equilibration sweeps and $4000$ saved configurations per chain, separated by five hybrid sweeps.
Groups of four chains are initialized with positive and negative uniform fields and two random fields with different amplitudes.
For the moment uncertainties, we use the largest block standard error obtained with block lengths $50,100,200,250$.
For histogram uncertainties, we use the largest estimate from block lengths $100,200,400$, with magnetization bins chosen symmetrically about zero.

\subsection{CNF training and Metropolis correction}
\label{ssec:frgs-app:cnf-implementation}

We use the lattice CNF of Gerdes \textit{et al.} \cite{gerdes2023learning} as implemented in \texttt{jaxlft}, with the Gaussian covariance $G_0=(D_\kappa+m^2)^{-1}$ and $m^2=1/16$.
The velocity field uses periodic convolutions of odd functions of the local field, with kernel coefficients parametrized in a Gaussian time basis.
Weight sharing under rotations and reflections of the square lattice imposes the corresponding spatial symmetries, and the odd field basis imposes $\mathbb Z_2$ equivariance.
Evaluating the divergence in Eq.~\eqref{eq:frgs:cnf-log-density} requires only the dependence of the velocity at each site on the field at the same site.
The on-site terms can be differentiated analytically, giving a divergence evaluation cost of $O(N)$ for fixed basis sizes.

For pretraining, we construct pairs from the LPA$^\prime$ flow and minimize the mean-squared velocity error in Eq.~\eqref{eq:frgs:regression}.
In the implementation, generation runs forward in $s=1-t$, so the teacher velocity carries a minus sign when expressed as $d\phi/ds$.
We use Adam with learning rate $10^{-3}$ for this regression and take the pretrained checkpoints after $74{,}282$ updates at $L=32$ and $75{,}000$ updates at $L=64$.
We initialize the CNF without pretraining with a zero velocity.

For reverse-KL training, both models use batches of $64$ Gaussian inputs, and we integrate the configuration and its log density together using $50$ fourth-order Runge--Kutta steps.
At $L=32$, we use Adam with learning rate $10^{-4}$ for $21{,}000$ updates.
At $L=64$, we use Adam with $(\beta_1,\beta_2)=(0.8,0.9)$ and an initial learning rate of $5\times10^{-3}$, with an exponential decay factor of $0.1$ per $8000$ updates, and compare the models after $15{,}000$ updates.
The global gradient norm is clipped at $10$ during regression and reverse-KL training.

For the $L=32$ comparison, we evaluate the importance ESS ratio at each training checkpoint using the same $256$ Gaussian inputs for both models.
After $21{,}000$ reverse-KL updates, we initialize $16$ independent MH chains per CNF from equilibrated MCMC configurations.
We obtain the proposal density of each starting field by inverse integration and evaluate that of each subsequent proposal during forward generation, using $50$ fourth-order Runge--Kutta steps in either direction.
After a rejection, we retain the current state and its weight.
Table~\ref{tab:frgs:cnf-efficiency} uses the first $32{,}768$ updates of each chain, with no warm-up discarded.
The effective sample size for $m^2$ is computed from the split chains using Geyer's initial positive and monotone sequence, and dividing by the total number of proposals gives the ESS per proposal.
We then continue each chain for $1{,}048{,}576$ updates and use the resulting $16{,}777{,}216$ proposals and the same number of post-update states per CNF to estimate the magnetization distributions in Fig.~\ref{fig:frgs:overview}(e).
The separate MCMC reference in the figure and table consists of $200$ chains, each with $5000$ hybrid equilibration sweeps followed by $5000$ saved configurations spaced by $120$ hybrid sweeps.

At $L=64$, we initialize both sets of $16$ MH chains from the same final configurations of equilibrated MCMC chains.
We use $65{,}536$ proposals per chain and share the Gaussian inputs and uniform random numbers for the MH decisions between models.
We integrate the proposal ODE with $50$ fourth-order Runge--Kutta steps.
In a separate check with eight chains, doubling the number of integration steps for the first $2048$ proposals per chain changed the acceptance rate by less than $10^{-4}$ for each model.
The equilibrium MCMC reference at $r=-1.24$ consists of $200$ chains, each with $10{,}000$ hybrid equilibration sweeps followed by $5000$ saved configurations spaced by $80$ hybrid sweeps, for a total of $1{,}000{,}000$ configurations.

\subsection{Monte Carlo standard errors}
\label{ssec:frgs-app:cnf-standard-errors}

For each MH estimate of $\langle m^2\rangle$ in Table~\ref{tab:frgs:cnf-efficiency}, we divide the sample standard deviation of $m^2$ across all recorded states by the square root of the split-chain ESS for $m^2$.
For the MCMC reference estimate, we split the saved configurations in each chain into nonoverlapping blocks of $100$ and compute the mean of $m^2$ in each block.
We average the within-chain sample variances of the block means, divide by the total number of blocks across all chains, and take the square root.

\subsection{Estimation of the second-moment correlation length}
\label{ssec:frgs-app:second-moment-correlation-length}

To estimate the second-moment correlation length quoted in Section~\ref{ssec:frgs:cnf-results}, we use the $16{,}000$ equilibrium configurations from the direct-sampling comparison at $L=32$ and $r=-1.24$ (Appendix~\ref{ssec:frgs-app:generation-validation-details}).
We define the structure factor $\mathcal S(\bm k)=\langle|\widetilde\phi_{\bm k}|^2\rangle$ using the orthonormal lattice Fourier transform $\widetilde\phi_{\bm k}$.
By $\mathbb Z_2$ symmetry, $\langle\phi_x\rangle=0$, so the zero-momentum structure factor is $\mathcal S(\bm 0)=N\langle m^2\rangle$.
We average the structure factor over the two lattice directions at the smallest nonzero momentum $p_{\min}=2\pi/L$ to obtain
\begin{align}
 \xi_{\rm 2nd}
 &=\frac{1}{2\sin(\pi/L)}
 \left[\frac{\mathcal S(\bm 0)}{
 [\mathcal S(p_{\min}\hat e_1)+\mathcal S(p_{\min}\hat e_2)]/2}-1\right]^{1/2}.
 \label{eq:frgs-app:second-moment-correlation-length}
\end{align}
The zero-mode structure factor is $197.04$ and the average at the smallest nonzero momentum is $15.08$, giving $\xi_{\rm 2nd}/L\simeq0.554$.

\section{Additional numerical results}

We supplement the two-dimensional benchmarks in the main text with direct sampling and CNF pretraining on a $64\times64$ lattice.
We also compare the relaxation of MCMC chains initialized from FRG-generated and simpler configurations.

\subsection{\texorpdfstring{Direct FRG sampling on the $64\times64$ lattice}{Direct FRG sampling on the 64 x 64 lattice}}
\label{sec:frgs-app:large-lattice}

We repeat the direct generation experiment in Section~\ref{ssec:frgs:two-dimensional} on a periodic $64\times64$ lattice.
We use the same couplings as at $L=32$, namely $r=-1.35$, $-1.27$, $-1.24$, $-1.22$, $-1.15$, and $-1.10$.
We train a separate CNN on LPA$^\prime$ teachers at each value of $r$.

\begin{figure*}[t]
 \centering
 \includegraphics[width=.85\textwidth]{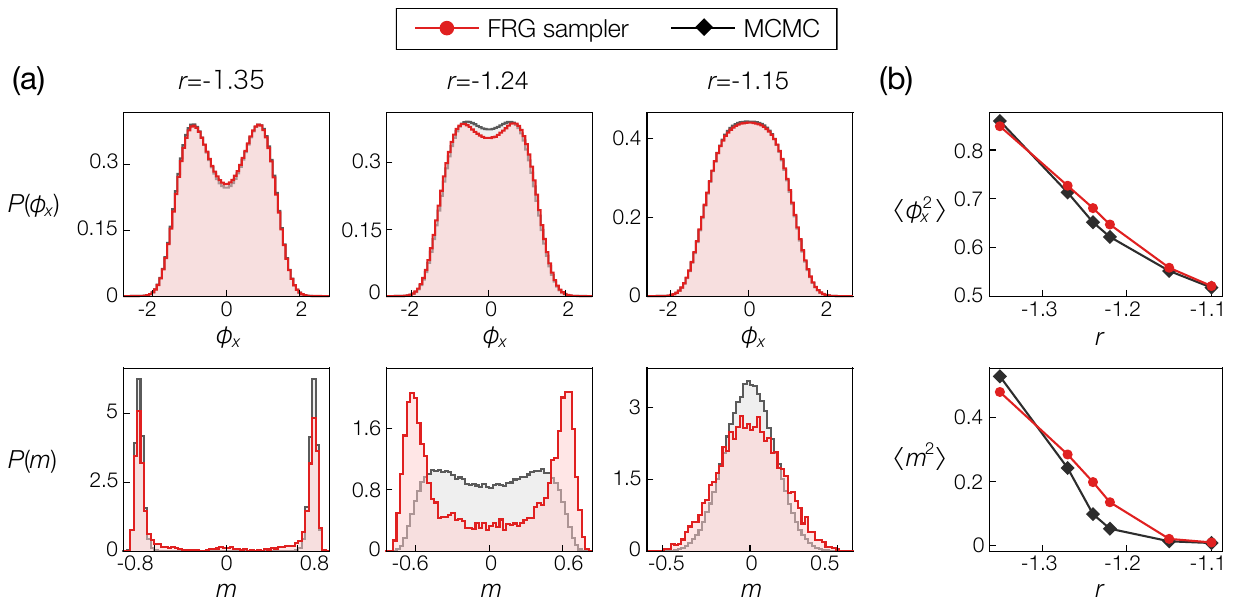}
 \caption{\textbf{Direct FRG sampling from $\phi^4$ theory on a $64\times64$ lattice.}
 We set $\kappa=g=1$.
 Panel (a) shows histograms of the local field and magnetization from $8{,}192$ FRG-generated samples (red) and samples from independent MCMC runs (black).
 Panel (b) shows the corresponding second moments. Both panels use the conventions of Fig.~\ref{fig:frgs:2d32-comparison}.}
 \label{fig:frgs:2d64-comparison}
\end{figure*}

Figure~\ref{fig:frgs:2d64-comparison} compares the generated distributions and their second moments with independent MCMC results.
As on the $32\times32$ lattice, the local-field distributions closely follow the reference, and the magnetization distributions capture the change from two peaks in the ordered regime to a single peak in the disordered regime.
The generated magnetization distribution also narrows in the disordered regime as $L$ increases, in agreement with the reference.

Near the transition, the discrepancy in collective fluctuations is more pronounced.
At $r=-1.24$, the generated distribution has excess weight at large $|m|$ at both lattice sizes, and the resulting overestimate of $\langle m^2\rangle$ is larger on the $64\times64$ lattice.

\begin{figure*}[t]
 \centering
 \includegraphics[width=\linewidth]{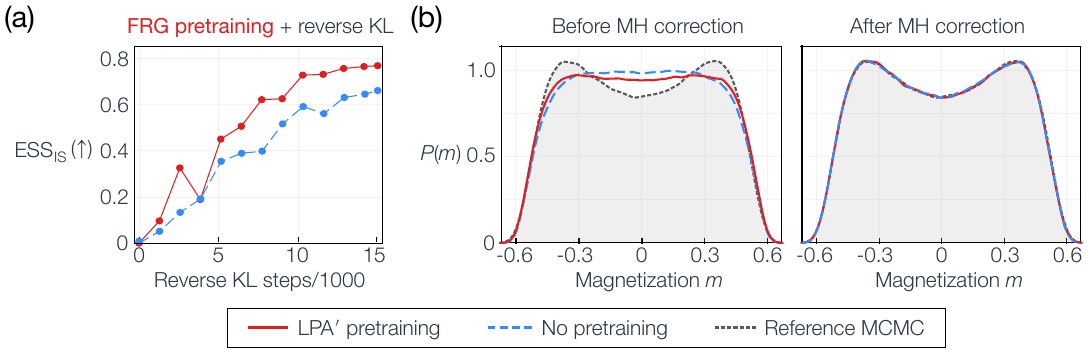}
 \caption{\textbf{FRG pretraining of a continuous normalizing flow on a $64\times64$ lattice.}
 (a) Importance ESS ratio during reverse-KL training, estimated from $4096$ generated configurations.
 (b) Magnetization distributions before (left) and after (right) independent MH correction for the CNFs after $15{,}000$ reverse-KL updates.
 The CNF curves follow the styles in Fig.~\ref{fig:frgs:overview}(d) and (e).}
 \label{fig:frgs-app:cnf-pretraining-l64}
\end{figure*}

\subsection{\texorpdfstring{CNF pretraining on the $64\times64$ lattice}{CNF pretraining on the 64 x 64 lattice}}
\label{ssec:frgs-app:large-lattice-cnf}

We compare the CNFs with and without FRG pretraining on the periodic $64\times64$ lattice at $r=-1.24$ and $\kappa=g=1$ (Appendix~\ref{ssec:frgs-app:cnf-implementation}).
Figure~\ref{fig:frgs-app:cnf-pretraining-l64}(a) tracks the importance ESS ratio during reverse-KL training using $4096$ fixed Gaussian inputs shared by both models.
After $15{,}000$ updates, LPA$^\prime$ pretraining raises the ratio from $0.661$ to $0.768$.
The increase is smaller than at $L=32$, where a separate evaluation using $131{,}072$ proposals per model gave ratios of $0.386$ without pretraining and $0.662$ with pretraining after $21{,}000$ updates.

The uncorrected proposals assign excess probability near zero magnetization (left plot in Fig.~\ref{fig:frgs-app:cnf-pretraining-l64}(b)).
Pretraining reduces the probability of $|m|<0.1$ from $0.198$ to $0.189$, bringing it slightly closer to the MCMC reference value of $0.171$.
After MH correction, the magnetization distributions of both models are close to the reference (right plot in Fig.~\ref{fig:frgs-app:cnf-pretraining-l64}(b)).
Pretraining increases the ESS per proposal for $m^2$ by a factor of about $1.6$ (Table~\ref{tab:frgs-app:cnf-efficiency-l64}).
In Fig.~\ref{fig:frgs-app:cnf-pretraining-l64}(b), we estimate the magnetization densities with Gaussian kernels of bandwidth $0.018$, using $1{,}048{,}576$ proposals per CNF before MH correction, the same number of chain states after correction, and the MCMC reference configurations.

\begin{table*}[t]
 \centering
 \caption{\textbf{Independent MH performance on a $64\times64$ lattice.}
 We use $16$ chains with $65{,}536$ proposals per chain for each model.
 The ESS per proposal is computed for $m^2$, and uncertainties are one standard error.}
 \label{tab:frgs-app:cnf-efficiency-l64}
 \begin{tabular}{@{}lccc@{}}
 \hline
 Sampler & Acceptance rate & ESS per proposal & $\langle m^2\rangle$ \\
 \hline
 No pretraining & $64.29\%$ & $0.294$ & $0.09713\pm0.00015$ \\
 FRG pretraining & $71.18\%$ & $0.458$ & $0.09739\pm0.00012$ \\
 Reference MCMC & -- & -- & $0.09726\pm0.00009$ \\
 \hline
 \end{tabular}
\end{table*}

\subsection{MCMC relaxation from FRG-generated configurations}
\label{ssec:frgs:equilibration}

We assess the FRG-generated configurations as starting points for MCMC by comparing them with independent standard-normal fields and spatially uniform fields.
For each coupling and initialization, we evolve $1024$ chains using either checkerboard Metropolis sweeps or hybrid sweeps that add an embedded-sign Swendsen--Wang update \cite{metropolis1953equation,swendsen1987nonuniversal,brower1989embedded}.
The uniform fields have amplitudes $\pm\sqrt{-r/g}$ in equal proportions for $r<0$ and are zero for $r\geq0$.

\begin{figure*}[t]
 \centering
 \includegraphics[width=\linewidth,height=.60\textheight,keepaspectratio]{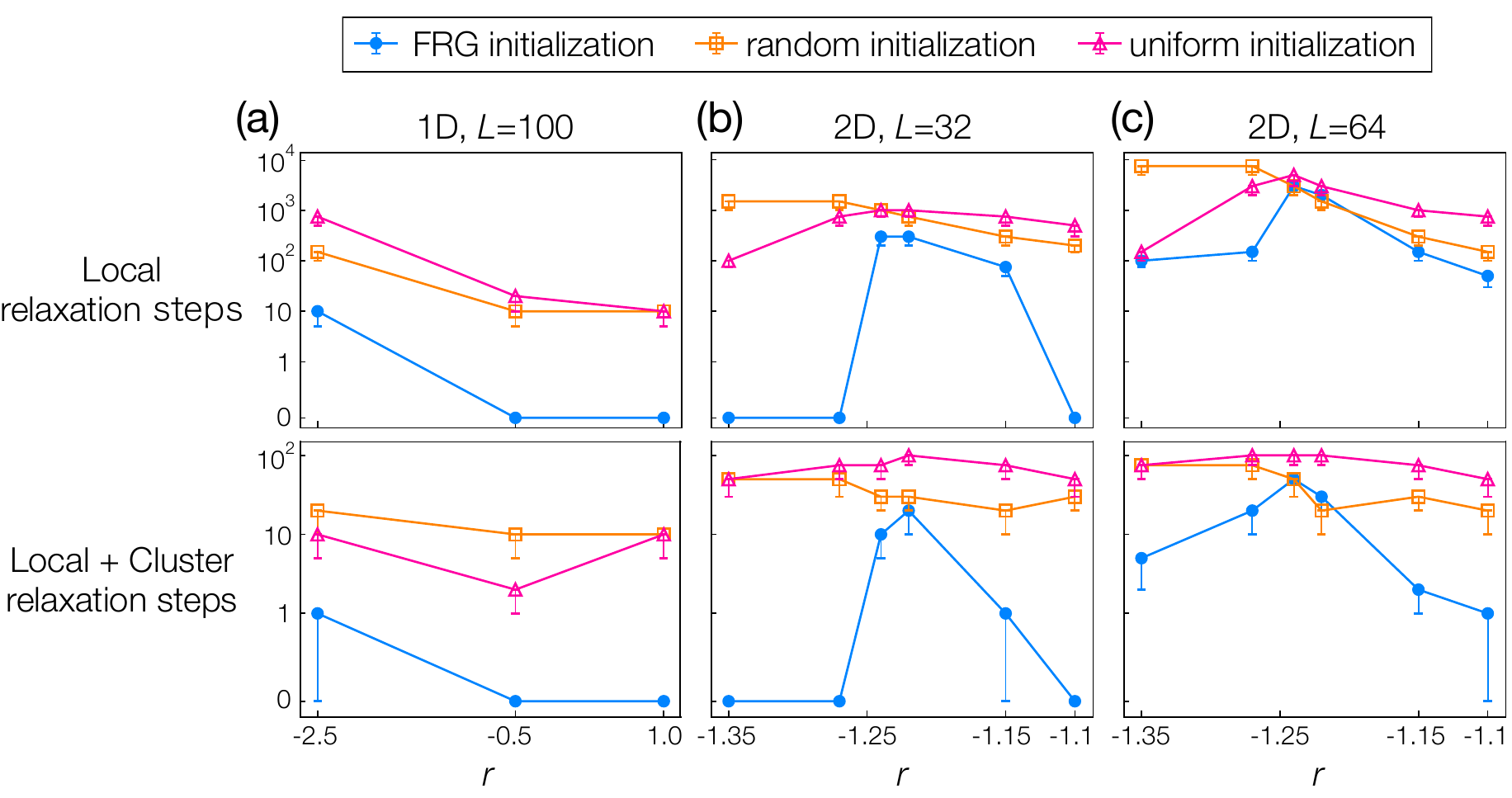}
 \caption{\textbf{MCMC relaxation from different initial configurations.}
 Panels (a), (b), and (c) correspond to the $L=100$ chain and the $L=32$ and $64$ square lattices, respectively.
 The top row uses local Metropolis updates, and the bottom row combines local and cluster updates.
 Light blue circles, orange squares, and magenta triangles denote FRG-generated, standard-normal, and uniform initial configurations, respectively.
 Each ensemble contains $1024$ chains.
 Bars give the interval between consecutive observations that brackets the estimated relaxation time.
 The vertical axes are linear on $[0,1]$ and logarithmic above $1$.}
 \label{fig:frgs:equilibration-steps}
\end{figure*}

We assess relaxation against independent equilibrium references using the second moments of the magnetization and the local field, together with the magnetization cumulative distribution function (CDF).
For each moment, the allowed difference is the sum of a $5\%$ relative tolerance and the simultaneous statistical uncertainty.
For the CDF, the tolerance is the larger of $0.08$ and the combined uncertainty of the empirical and reference CDFs, including the allowance for the quantile grid.
We take the first saved time from which all three diagnostics remain compatible with the reference, requiring at least two subsequent observations.
The intervals shown in Fig.~\ref{fig:frgs:equilibration-steps} bracket this time with consecutive observations, and zero denotes compatibility at initialization.
We report the number of MCMC sweeps for relaxation separately from the cost of generating the initial configurations.

Figure~\ref{fig:frgs:equilibration-steps} shows that FRG-generated starting configurations reduce the number of sweeps needed for relaxation over a broad range of couplings for both update schemes.
The benefit is smaller near the two-dimensional transition at $L=64$, where FRG-generated and random initializations have comparable relaxation times at $r=-1.22$ and $-1.24$.

\section{FRG sampling of the one-dimensional XY model}
\label{sec:frgs-app:appendix-rotor}

An auxiliary-field representation lets us apply the FRG teacher construction to the angular variables of the one-dimensional XY model.
We consider a periodic chain of $L$ planar spins $n_x=(\cos\theta_x,\sin\theta_x)$ with action
\begin{align}
 S_{\rm XY}[\theta]&=-\beta\sum_x\cos(\theta_{x+1}-\theta_x).
 \label{eq:frgs-app:xy-action}
\end{align}
We introduce a positive-definite matrix $J_{xy}=c\delta_{xy}+\beta(\delta_{y,x+1}+\delta_{y,x-1})$, with $c>2|\beta|$.
Since $|n_x|=1$, the diagonal shift contributes only a constant to the spin action.
The Hubbard--Stratonovich identity \cite{hubbard1959calculation} gives
\begin{widetext}
\begin{align}
 \exp\!\left[\frac12\sum_{x,y}n_x\cdot J_{xy}n_y\right]
 &\propto\int\mathcal D u\,
 \exp\!\left[-\frac12\sum_{x,y}u_x\cdot(J^{-1})_{xy}u_y
                  +\sum_x u_x\cdot n_x\right],
 \label{eq:frgs-app:xy-hs}
\end{align}
\end{widetext}
where $u_x$ is a two-component real auxiliary field.
Integrating the angles with measure $d\theta_x/(2\pi)$ produces the auxiliary-field action \cite{defenu2017nonperturbative}
\begin{align}
 S_{\rm HS}[u]
 &=\frac12\sum_{x,y}u_x\cdot(J^{-1})_{xy}u_y
   -\sum_x\ln I_0(|u_x|),
 \label{eq:frgs-app:xy-auxiliary-action}
\end{align}
with $I_0$ the modified Bessel function.
This action has a Gaussian quadratic term and a local radial interaction, to which the FRG construction can be applied using a radial potential approximation.
The rescaled auxiliary field plays the role of $\phi$ in the teacher and generation formulas of the main text.

Once an auxiliary-field configuration has been generated, we reconstruct the angles by sampling independently from the conditional von Mises distributions
\begin{align}
 p(\theta_x\mid u_x)
 &=\frac{\exp[|u_x|\cos(\theta_x-\arg u_x)]}{2\pi I_0(|u_x|)}.
 \label{eq:frgs-app:xy-angle-reconstruction}
\end{align}
We characterize the reconstructed spin configurations by the spin correlation and the winding number,
\begin{align}
 C(\ell)&=\frac1L\sum_x\langle\cos(\theta_{x+\ell}-\theta_x)\rangle,\\
 Q[\theta]&=\frac1{2\pi}\sum_x
 \operatorname{Arg}\exp[i(\theta_{x+1}-\theta_x)].
 \label{eq:frgs-app:xy-observables}
\end{align}
Together, $C(\ell)$ and the distribution of $Q$ probe spatial correlations and the relative populations of winding sectors.

For a numerical illustration, we set $L=100$, $\beta=10$, and $c=2.2\beta$, giving the Gaussian reference covariance $G_0(k)=c+2\beta\cos k$.
We use an $O(2)$-invariant local-potential approximation for the interaction part of the auxiliary-field effective action, retaining the quadratic kernel $J^{-1}$.
The radial potential is resolved on $401$ points over $0\leq |u|\leq100$, with $401$ saved RG times.
We integrate the flow using BDF with relative and absolute tolerances $10^{-7}$ and $10^{-9}$ and maximum time step $0.005$.
The heat cutoff satisfies $K_0(\pi)=0.99$ and $K_1(0)=10^{-4}$.

We train an $O(2)$-equivariant periodic residual CNN with $32$ vector channels, $25$ residual layers, kernel size $5$, and a $64$-component time embedding.
We train with $492{,}908$ Adam updates at learning rate $10^{-3}$, using eight uniformly sampled RG times and $32$ mean fields per time in each update.
We use a mixture of Fourier-mode widths scaled by $0.85$, $1$, and $1.15$ relative to the calibrated widths, and include winding backgrounds with indices $-2,\ldots,2$ in $25\%$ of teacher proposals.
We generate $4096$ configurations using RK4 with nominal time step $1/256$, subdividing the integration intervals at the hard-cutoff switching times.
For a test set of $256$ configurations, doubling the number of steps leaves the measured winding numbers unchanged.

At $L=100$ and $\beta=10$, the winding number $Q$ remained in its initial sector throughout $6{,}000$ sweeps in each of four chains evolved with local angle heat-bath updates.
The independent MCMC reference uses angle heat-bath and winding Metropolis updates on $12$ chains, each with $5000$ equilibration sweeps and $100{,}000$ measurement sweeps.
Reference errors use the larger of the $1000$-sweep block estimate and the standard error across chain means; the correlation function also agrees with an independent finite-chain transfer-matrix calculation.

\begin{figure*}[t]
 \centering
 \includegraphics[width=0.7\linewidth]{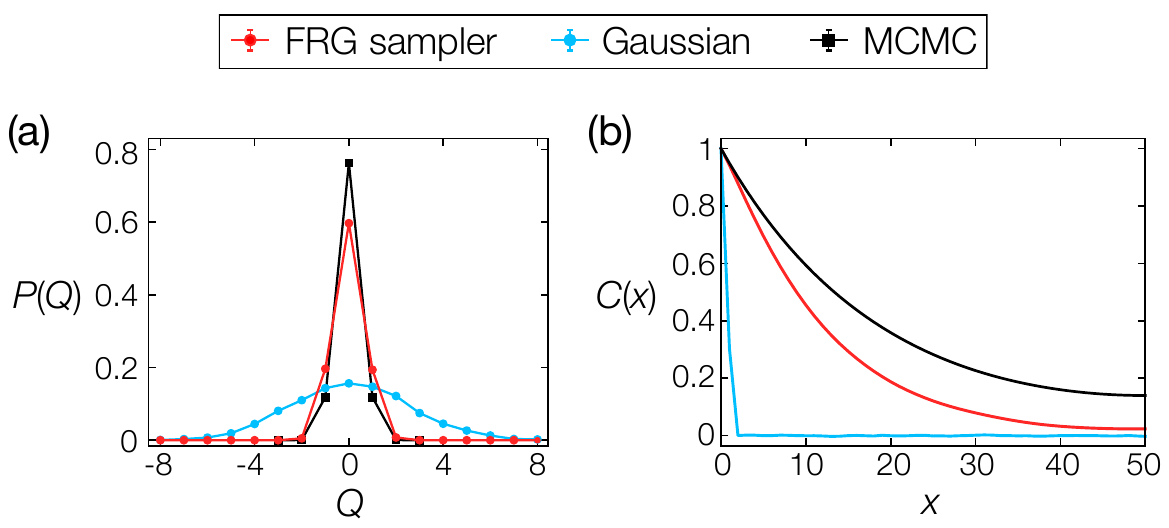}
 \caption{\textbf{FRG sampling of the one-dimensional classical XY model.}
 We use a periodic chain with $L=100$, $\beta=10$, and auxiliary-field parameter $c=2.2\beta$.
 (a) Winding-number distribution $P(Q)$ and (b) spin correlation $C(x)$ for the FRG sampler (red), Gaussian baseline (light blue), and independent MCMC reference (black).
 Each generated ensemble contains $4096$ configurations.
 The Gaussian baseline uses the same initial auxiliary fields without RG transport, followed by conditional von Mises reconstruction of the angles.
 Error bars are negligible in both panels.}
 \label{fig:frgs-app:xy-generation}
\end{figure*}

Figure~\ref{fig:frgs-app:xy-generation} compares FRG-generated configurations with the MCMC reference and a Gaussian auxiliary-field baseline reconstructed through the same conditional angle distribution.
The transport narrows the winding-number distribution, reducing $\langle Q^2\rangle$ from $6.46$ for the Gaussian baseline to $0.441$, closer to the reference value of $0.240$.
It also generates spatial correlations extending well beyond those of the Gaussian baseline.
The generated winding distribution remains broader than the reference, and the sampler underestimates long-distance correlations.

\bibliography{reference}

\end{document}